\documentclass[final,5p,times]{elsarticle}
\usepackage{amsmath,amssymb,booktabs,tabularx,array,graphicx}
\usepackage{tikz,pgfplots}
\usepackage{placeins,stfloats}
\usetikzlibrary{arrows.meta,positioning}
\pgfplotsset{compat=1.18}
\usepackage{xurl}
\usepackage{microtype}
\usepackage[hidelinks,pdfusetitle=false]{hyperref}
\hypersetup{
  pdftitle={When Does Learning Matter? Evaluating the Benefits and Costs of Learning under Restricted RAN Control},
  pdfauthor={Gerasimos Papanikolaou-Ntais, Athanasios Kanavos, Alexandros Kaloxylos}}
\newcolumntype{Y}{>{\raggedright\arraybackslash}X}
\newtheorem{proposition}{Proposition}

\definecolor{deadlineblue}{HTML}{255879}
\definecolor{ridgeteal}{HTML}{087269}
\definecolor{nativegray}{HTML}{5F6471}
\definecolor{thresholdorange}{HTML}{A3552C}

\journal{Computer Communications}
\biboptions{sort&compress}

\begin{document}
\newcommand{\OverloadLoad}{3}
\newcommand{\OverloadBlocks}{20}
\newcommand{\BurstRidge}{25.62}
\newcommand{\SustainedRidge}{13.77}
\newcommand{\SustainedPF}{1.83}
\newcommand{\SustainedCap}{7.23}
\newcommand{\SustainedQoS}{99.80}
\newcommand{\SustainedNative}{99.80}
\newcommand{\SustainedGain}{6.54}
\newcommand{\SustainedPFGain}{11.94}
\newcommand{\BurstGain}{6.75}
\newcommand{\RidgeBurstFour}{33.54}
\newcommand{\RidgeBurstEight}{17.71}
\newcommand{\RidgeSustainedFour}{24.29}
\newcommand{\RidgeSustainedEight}{3.25}
\newcommand{\RidgeSustainedGainFour}{12.08}
\newcommand{\RidgeSustainedGainEight}{1.00}
\newcommand{\RidgeBurstGainEight}{2.50}
\newcommand{\RidgeSustainedPFGainFour}{22.07}
\newcommand{\RidgeSustainedPFGainEight}{1.82}
\newcommand{\FixedEightBurstPF}{24.13}
\newcommand{\CalibrationSustainedPF}{1.59}
\newcommand{\SustainedEightQosInterruptions}{2403}
\newcommand{\SustainedEightRidgeInterruptions}{201}
\newcommand{\SustainedEightPFInterruptions}{0}
\newcommand{\ArchPooledRidge}{36.81}
\newcommand{\ArchPooledDeadline}{31.97}
\newcommand{\ArchPooledPF}{28.27}
\newcommand{\ArchPooledGain}{4.83}
\newcommand{\ArchPooledLower}{2.92}
\newcommand{\ArchPooledUpper}{6.92}
\newcommand{\ArchFourGain}{7.41}
\newcommand{\ArchEightGain}{2.26}
\newcommand{\ArchFourRidge}{42.77}
\newcommand{\ArchEightRidge}{30.84}
\newcommand{\ArchHoldoutRidge}{28.30}
\newcommand{\ArchHoldoutGain}{-0.43}
\newcommand{\HighRidge}{91.15}
\newcommand{\HighPF}{95.96}
\newcommand{\HighRidgeVsPF}{-4.82}
\newcommand{\HighRidgeVsCap}{-2.73}
\newcommand{\AperiodicXGB}{49.05}
\newcommand{\AperiodicPF}{64.29}
\newcommand{\AperiodicLoss}{-15.24}
\newcommand{\BurstFourPF}{18.54}
\newcommand{\BurstFourCap}{22.53}
\newcommand{\BurstFourRidge}{33.54}
\newcommand{\BurstFourQoS}{99.90}
\newcommand{\BurstFourNative}{99.90}
\newcommand{\SustainedFourPF}{2.23}
\newcommand{\SustainedFourCap}{12.21}
\newcommand{\SustainedFourRidge}{24.29}
\newcommand{\SustainedFourQoS}{99.87}
\newcommand{\SustainedFourNative}{99.88}
\newcommand{\BurstEightPF}{11.91}
\newcommand{\BurstEightCap}{15.21}
\newcommand{\BurstEightRidge}{17.71}
\newcommand{\BurstEightQoS}{99.97}
\newcommand{\BurstEightNative}{99.93}
\newcommand{\SustainedEightPF}{1.43}
\newcommand{\SustainedEightCap}{2.25}
\newcommand{\SustainedEightRidge}{3.25}
\newcommand{\SustainedEightQoS}{99.74}
\newcommand{\SustainedEightNative}{99.73}

\newcommand{\OneSecondFourRidgeGapsTwo}{370}
\newcommand{\OneSecondFourRidgeGapsFour}{4}
\newcommand{\OneSecondFourQoSGapsTwo}{2,058}
\newcommand{\OneSecondFourQoSGapsFour}{37}
\newcommand{\OneSecondEightRidgeGapsTwo}{14,325}
\newcommand{\OneSecondEightRidgeGapsFour}{201}
\newcommand{\OneSecondEightQoSGapsTwo}{3,391}
\newcommand{\OneSecondEightQoSGapsFour}{2,403}
\newcommand{\OneSecondPooledRidgeGapsTwo}{14,695}
\newcommand{\OneSecondPooledRidgeGapsFour}{205}
\newcommand{\OneSecondPooledQoSGapsTwo}{5,449}
\newcommand{\OneSecondPooledQoSGapsFour}{2,440}
\newcommand{\GrantsFour}{0.94}
\newcommand{\GroupsFour}{3.00}
\newcommand{\DonorsFour}{3.60}
\newcommand{\TwoDonorsFour}{100.00}
\newcommand{\ZeroFour}{3.93}
\newcommand{\JointFour}{0.00}
\newcommand{\GrantsEight}{0.65}
\newcommand{\GroupsEight}{1.50}
\newcommand{\DonorsEight}{7.58}
\newcommand{\TwoDonorsEight}{100.00}
\newcommand{\ZeroEight}{97.48}
\newcommand{\JointEight}{86.94}
\newcommand{\PipelineTailCount}{87}
\newcommand{\PipelineLastTailCount}{60}
\newcommand{\BalancedMaximum}{1.917}
\newcommand{\DeadlineFourProfile}{0.483/0.569/3.664}
\newcommand{\DeadlineFourOwnSkips}{0}
\newcommand{\DeadlineEightProfile}{0.632/0.791/3.810}
\newcommand{\DeadlineEightOwnSkips}{39}
\newcommand{\DeadlineSixteenProfile}{0.912/1.093/4.057}
\newcommand{\DeadlineSixteenOwnSkips}{93}
\newcommand{\RidgeFourProfile}{0.567/0.672/3.701}
\newcommand{\RidgeFourOwnSkips}{8}
\newcommand{\RidgeEightProfile}{0.714/0.830/3.861}
\newcommand{\RidgeEightOwnSkips}{22}
\newcommand{\RidgeSixteenProfile}{1.002/1.268/4.202}
\newcommand{\RidgeSixteenOwnSkips}{77}

\newcommand{\SharedTraces}{40}
\newcommand{\SharedLearned}{94.97}
\newcommand{\SharedPF}{71.13}
\newcommand{\SharedQoS}{71.13}
\newcommand{\SharedDeadline}{86.43}
\newcommand{\SharedRule}{84.36}
\newcommand{\SharedReactive}{75.37}
\newcommand{\SharedTold}{93.60}
\newcommand{\SharedSplit}{96.73}
\newcommand{\SharedFew}{94.29}
\newcommand{\SharedScrambledLearned}{52.62}
\newcommand{\SharedScrambledPF}{69.07}
\newcommand{\SharedCharged}{91.87}
\newcommand{\SharedDemoLearned}{96.21}
\newcommand{\SharedDemoQoS}{96.41}
\newcommand{\SharedVsPF}{$+$23.84}
\newcommand{\SharedVsPFCI}{[$+$18.52, $+$29.52]}
\newcommand{\SharedVsDeadline}{$+$8.54}
\newcommand{\SharedVsDeadlineCI}{[$+$5.11, $+$12.56]}
\newcommand{\SharedVsRule}{$+$10.61}
\newcommand{\SharedVsRuleCI}{[$+$7.20, $+$14.38]}
\newcommand{\SharedVsReactive}{$+$19.60}
\newcommand{\SharedVsReactiveCI}{[$+$14.61, $+$25.30]}
\newcommand{\SharedGaps}{1,337}
\newcommand{\SharedQoSGaps}{193}
\newcommand{\SharedBackground}{97.2}
\newcommand{\SharedSkipped}{317}
\newcommand{\SharedPipeMedian}{0.57}
\newcommand{\SharedPipeTail}{2.20}
\newcommand{\SharedReactiveVsPF}{$+$4.24}
\newcommand{\SharedReactiveVsPFCI}{[$+$2.63, $+$5.90]}
\newcommand{\SharedToldGap}{$+$1.37}
\newcommand{\SharedToldGapCI}{[$+$0.35, $+$2.44]}
\newcommand{\SharedSplitGap}{$-$1.76}
\newcommand{\SharedSplitGapCI}{[$-$3.53, $+$0.04]}
\newcommand{\SharedLinearVsReactive}{$+$0.33}
\newcommand{\SharedLinearVsReactiveCI}{[$-$1.38, $+$2.12]}
\newcommand{\SharedLinear}{75.69}
\newcommand{\SharedNoCue}{74.38}
\newcommand{\SharedLearnedCI}{[93.36, 96.49]}
\newcommand{\SharedBackgroundLower}{96.8}
\newcommand{\SharedUELower}{94.0}
\newcommand{\SharedToldGaps}{1,329}
\newcommand{\SharedChargedLoss}{3.10}
\newcommand{\SharedChargedRule}{83.06}
\newcommand{\SharedChargedReactive}{72.45}
\newcommand{\SharedDecisions}{20,000}
\newcommand{\SharedTimes}{0.57/1.25/2.20}
\newcommand{\SharedRuleTimes}{0.10/0.41/0.51}
\newcommand{\SharedReactiveTimes}{0.08/0.17/0.44}
\newcommand{\SharedSkill}{0.82}
\newcommand{\SharedLinearSkill}{0.03}
\newcommand{\SharedRuleSkill}{0.18}
\newcommand{\SharedThirtyLearned}{87.97}
\newcommand{\SharedThirtyVsPF}{$+$18.34}
\newcommand{\SharedThirtyVsDeadline}{$+$2.59}
\newcommand{\SharedThirtyVsDeadlineCI}{[$+$0.62, $+$4.55]}
\newcommand{\SharedUnlimitedLearned}{88.02}
\newcommand{\SharedUnlimitedVsPF}{$+$19.17}
\newcommand{\SharedUnlimitedVsDeadline}{$+$2.46}
\newcommand{\SharedUnlimitedVsDeadlineCI}{[$+$0.55, $+$4.38]}
\newcommand{\SharedBigBursts}{101}
\newcommand{\SharedBigPF}{0.0}
\newcommand{\SharedBigDeadline}{14.1}
\newcommand{\SharedBigLearned}{76.7}
\newcommand{\SharedLeftDeadline}{7.9}
\newcommand{\SharedLeftLearned}{3.1}
\newcommand{\SharedHeadLearned}{8.5}
\newcommand{\SharedHeadDeadline}{1.9}

\begin{frontmatter}
\title{When Does Learning Matter? Evaluating the Benefits and Costs of Learning under Restricted RAN Control}
\author[piraeus]{Gerasimos Papanikolaou-Ntais\corref{corresponding}}
\ead{mpsp2540@unipi.gr}
\author[peloponnese]{Athanasios Kanavos}
\author[peloponnese]{Alexandros Kaloxylos}
\affiliation[piraeus]{organization={Department of Informatics, University of Piraeus},
  addressline={80 Karaoli \& Dimitriou Str.}, city={Piraeus}, postcode={185 34},
  country={Greece}}
\affiliation[peloponnese]{organization={Department of Informatics and Telecommunications, University of Peloponnese},
  city={Tripoli}, postcode={221 31}, country={Greece}}
\cortext[corresponding]{Corresponding author}

\begin{abstract}
Many downlink applications need packets to arrive before a deadline, and programmable radio access networks let external controllers, including learned ones, influence how a base station shares its resources. Such controllers often act through a restricted interface, while the base station keeps the final scheduling decisions. It is unclear when learning improves enough on native scheduling and simple rules to justify its cost and risk. We study this question for learned control of per-user resource ceilings in a simulated 5G New Radio downlink. Our evaluation asks in turn whether the interface can affect the required service, whether an action can take effect in time, whether a learned controller can choose useful actions, and whether the gains justify deployment. We compare native schedulers, deterministic caps and learned caps on matched traffic, from short bursts to sustained overload. Under one second of overload, learned caps that react to observed packets deliver \SustainedRidge\% of urgent packets on time, compared with \SustainedCap\% for deterministic caps and \SustainedQoS\% for native quality-of-service ranking. In a scenario constructed to favor foresight, where urgent and bulk data share one flow and a stable pattern announces each burst, a learned forecast delivers \SharedLearned\% on time, compared with \SharedPF\% for native quality-of-service ranking. No tested regime met our full deployment criteria, which combine absolute delivery, gain over simpler methods and protection of background traffic. These results suggest considering learning when native scheduling cannot identify urgent data and predictable patterns leave time to act.
\end{abstract}

\end{frontmatter}

\section{Introduction}
A downlink packet can arrive intact and still be too late for the application. Programmable radio access network (RAN) interfaces can expose resource limits while the base station decides which users and bytes to serve \cite{oran2024e2,longhi2025tailoran,polese2023coloran}. We ask under what conditions learning provides sufficient incremental benefit to justify deployment within such a restricted interface.

We evaluate four questions. Can the interface influence the required service? Can an intervention take effect by the deadline? Can a learned selector identify useful interventions from causal observations? Does it improve enough on deterministic control to justify additional processing, background service risk and maintenance? We use matched native baselines, a feasibility analysis, matched action replays and paired policy trajectories to address these questions. The reduced grant model and timing condition diagnose why an intervention may fail. Paired trajectories test whether useful actions compose into a practically meaningful gain.

The case study exposes per-user ceilings on physical resource blocks (PRBs) in new downlink grants. All cap selectors use the same action interface. Stock quality-of-service (QoS) ranking supplies a native benchmark with direct authority over recipient selection. Its performance informs the decision to add an external controller. The controlled comparison of learning is between cap selectors. We test population, traffic, clock and radio transfer, then assess deployment costs through isolated execution, matched activation replay, background interruptions and training provenance.

We contribute an evaluation that matches native schedulers and cap selectors, uses grant and deadline diagnostics to test individual interventions, and measures delivery over paired burst and sustained trajectories. The sustained experiment reveals a population split that a pooled gain obscures. Selectors that react to observed packets improve on deterministic caps under overload but remain far below native ranking. A constructed shared-flow scenario then separates the value of a learned forecast from that of the planner it feeds, and identifies conditions under which the forecast helps. We combine absolute delivery, incremental gain over both comparators, background service and measured execution in the decision to deploy a cap selector.

\begin{table*}[t]
\centering\footnotesize
\caption{Evaluation questions, comparisons and primary readouts. The supplement gives cohort sizes, splits and additional analyses.}
\label{tab:cohorts}
\begin{tabularx}{\textwidth}{@{}p{.24\textwidth}YY@{}}
\toprule
Question & Comparison & Readout \\
\midrule
\emph{Need and action space.} Can the interface affect service? & Native PF and QoS, direct rank diagnostics, and cap control & Timely delivery, grant redistribution and native service \\
\emph{Temporal.} Can a useful intervention act in time? & Matched prefixes, cap variants and decision clocks & Reachable grants, rescues, harms and useful cap opportunities \\
\emph{Information, gain and delivery.} Can learning choose useful actions and improve delivery? & Learned and deterministic caps on paired trajectories under matched clocks and menus & Incremental timely delivery, held-out transfer and service floors \\
\emph{Cost.} Do the gains justify deployment? & Controller kernels, processing pipelines and matched activation profiles & Latency, interruptions, training and operational costs \\
\bottomrule
\end{tabularx}
\end{table*}

\section{Related Work}
\subsection{Native scheduling for deadlines}
Deadline-aware scheduling balances the urgency of queued traffic with the service available on the current link and the needs of competing users. Modified largest weighted delay first combines head-of-line delay with the achievable rate relative to past throughput \cite{andrews2001mlwdf}. Bursty channel errors can change which deadline-based priority rule performs best \cite{shakkottai2002deadlines}. Delay-aware resource allocation also adjusts the trade-off between urgency and fairness \cite{varma2024qos}.

In 5G NR studies of extended reality, QoS-aware scheduling incorporates bearer requirements, while Lyapunov-based scheduling weighs queue backlogs and rate requirements against resource use \cite{koutlia2023qos,villegas2026lyapunov}. Native ranking can favor a user with a high-priority bearer. The logical-channel allocator decides which bytes fill the grant. An external ceiling only bounds the size of new grants. Experiment~1 benchmarks both native decisions on matched workloads before adding an external selector.

\subsection{Programmable control interfaces}
TailO-RAN changes per-user exponents in a proportional-fair (PF) ranking metric, while ColO-RAN exposes both slice resource shares and the choice of scheduler within each slice \cite{longhi2025tailoran,polese2023coloran}. O-RAN E2 exposes functions supported by each node \cite{oran2024e2}. xDevSM demonstrates portable enforcement of slice-level PRB quotas on OpenAirInterface and srsRAN \cite{feraudo2026xdevsm}. Such quotas constrain the resources a slice can use, leaving user selection to the underlying scheduler.

On a physical testbed, xSlice learns slice sizes online and balances throughput, latency, and reliability deficits in its regret metric \cite{yan2026xslice}. A training-free fuzzy xApp reports steadier latency than Q-learning in simulated slicing \cite{ertugrul2026fuzzy}. In earlier 5G NR vehicular work, a deterministic slack rule recovered most of the gain over PF while using the same weight menu and update cadence as the learned policies \cite{papanikolaountais2026weights}. The present study switches from changing scheduler weights to limiting new grants. It tests native recipient and byte selection, verifies the effect of individual caps on matched histories, and evaluates sustained overload at two population sizes.

Conventional near-real-time RAN control spans roughly 10 ms to 1 s \cite[Sec.~5.3.2]{oran2026architecture}. Distributed apps on a RAN node can act on shorter clocks \cite{lacava2025dapps}, as AUGUSTE illustrates with proactive uplink grants based on predicted arrivals \cite{elkael2026auguste}. With a per-user ceiling on new downlink grants, even a controller that identifies an urgent receiver relies on the native scheduler to reallocate freed PRBs and select bytes.

\subsection{Timing, prediction, and intervention evaluation}
Nota \emph{et al.} use backlog and a modeled service envelope to warn applications in time to fall back. LatencyScope models NR latency from frame and grant timing, processing, and remaining transmission service \cite{nota2026online,maghsoudnia2025latencyscope}. Timing also affects learning feedback. Wu \emph{et al.} realign stochastically delayed rewards with earlier actions to improve credit assignment \cite{wu2026delayaware}. Proposition~\ref{prop:timing} addresses command timing by asking whether a fresh cap command informed by a packet's release can take effect soon enough for its unassigned bytes to complete by the application deadline.

With direct packet selection, arrival predictions can improve timely throughput, and learning-augmented policies can use accurate predictions while retaining a worst-case guarantee \cite{chen2018prediction,liang2023lap}. Hendaoui \emph{et al.} use latency and reliability indicators to switch between proactive and reactive allocation and evaluate XGBoost on a slicing dataset \cite{hendaoui2025proactive}. Dang \emph{et al.} document reproducibility gaps in forecast-driven control \cite{dang2026forecasting}. Jin and Lee evaluate learned response prediction for direct resource-block allocation with delayed feedback \cite{jin2026worldmodel}. For caps, a prediction has decision value only if an available action can change service in time.

Hou \emph{et al.} estimate outcomes for unchosen apps from logs, using weighted conformal calibration to account for context-dependent app selection \cite{hou2025differentapp}. At the allocation level, Elhamirad \emph{et al.} fit a cross-layer causal model to account for load confounding and estimate per-user goodput under alternative direct PRB assignments \cite{elhamirad2026counterfactuals}. Our study executes candidate caps through the native scheduler from verified common histories. We compare each outcome with the nonbinding cap, counting rescued packets, newly missed deadlines and per-user background losses. The best realized utility in the tested menu is a retrospective reference for that prefix, window and continuation. Both selectors use only issue-time observations, and we evaluate their choices against this reference.

These studies motivate treating authority, timing and selection as parts of the same evaluation. We first establish what service a cap can change and how soon it can act. Matched replays identify beneficial actions from common histories, and paired rollouts test whether learning adds enough over deterministic caps and native scheduling to justify processing and background service costs.

\section{System and Control Interface}
\label{sec:system}
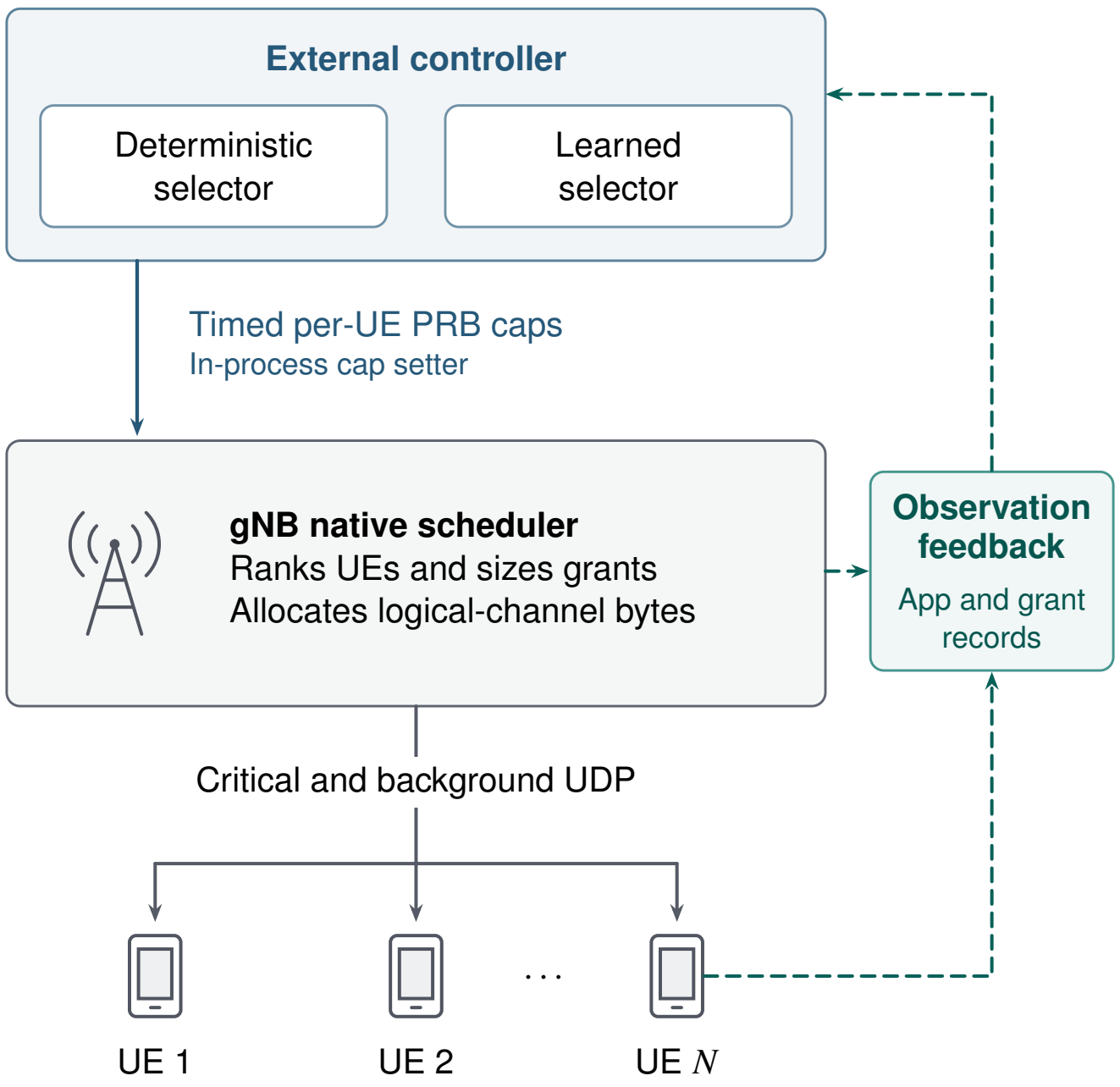
\begin{figure}[!b]
\centering
\begin{tikzpicture}[
  x=1pt, y=1pt,
  font=\footnotesize\sffamily,
  line cap=round,
  panel/.style={rounded corners=3pt, line width=0.55pt},
  selector/.style={panel, draw=deadlineblue!65, fill=white,
    minimum width=77pt, minimum height=27pt, align=center},
  command/.style={draw=deadlineblue, line width=0.8pt, -{Stealth[length=4pt]}},
  downlink/.style={draw=nativegray!90!black, line width=0.75pt,
    -{Stealth[length=4pt]}},
  observation/.style={draw=ridgeteal!85!black, densely dashed, line width=0.75pt,
    -{Stealth[length=4pt]}}
]
  \draw[panel, draw=deadlineblue!75, fill=deadlineblue!6] (0,0) rectangle (182,-56);
  \node[font=\footnotesize\sffamily\bfseries, text=deadlineblue] at (91,-11)
    {External controller};
  \node[selector] at (46,-35) {Deterministic\\selector};
  \node[selector] at (136,-35) {Learned\\selector};

  \draw[command] (29,-56) -- (29,-95);
  \node[anchor=west, align=left, text=deadlineblue] at (37,-75)
    {Timed per-UE PRB caps\\[-1pt]
      {\scriptsize In-process cap setter}};

  \draw[panel, draw=nativegray, fill=nativegray!6] (0,-96) rectangle (182,-155);
  \begin{scope}[shift={(24,-124)}, draw=nativegray!85!black, line width=0.75pt]
    \draw (-6,-15) -- (0,5) -- (6,-15) (-4,-9) -- (4,-9) (-2,-3) -- (2,-3);
    \fill[nativegray!85!black] (0,5) circle (1.1pt);
    \draw (-4,1) arc[start angle=225,end angle=135,radius=5.7pt];
    \draw (4,1) arc[start angle=-45,end angle=45,radius=5.7pt];
    \draw (-7,-2) arc[start angle=225,end angle=135,radius=9.9pt];
    \draw (7,-2) arc[start angle=-45,end angle=45,radius=9.9pt];
  \end{scope}
  \node[anchor=west, align=left] at (46,-125)
    {\textbf{gNB native scheduler}\\
     Ranks UEs and sizes grants\\
     Allocates logical-channel bytes};

  \draw[nativegray!90!black, line width=0.75pt] (91,-155) -- (91,-190)
    (33,-190) -- (149,-190);
  \node[fill=white, inner sep=2pt] at (91,-172) {Critical and background UDP};
  \foreach \x/\ue in {33/1,91/2,149/{$N$}} {
    \draw[downlink] (\x,-190) -- (\x,-203);
    \begin{scope}[shift={(\x,-215)}, draw=nativegray!85!black, line width=0.75pt]
      \draw[rounded corners=1.5pt, fill=white] (-5.7,-9) rectangle (5.7,9);
      \draw[fill=nativegray!10] (-3.7,-5) rectangle (3.7,6);
      \draw (-1,-7) -- (1,-7);
    \end{scope}
    \node at (\x,-234) {UE~\ue};
  }
  \node at (120,-216) {$\cdots$};

  \node[panel, draw=ridgeteal!75, fill=ridgeteal!6, align=center,
    inner xsep=3pt, inner ysep=5pt, minimum width=54pt,
    text=ridgeteal!75!black] (feedback) at (219,-125)
    {\textbf{Observation}\\[-1pt]\textbf{feedback}\\[2pt]
     {\scriptsize App and grant}\\[-1pt]{\scriptsize records}};
  \draw[observation] (182,-125) -- (feedback.west);
  \draw[observation] (155,-215) -| (feedback.south);
  \draw[observation] (feedback.north) |- (182,-19);
\end{tikzpicture}
\caption{Simulated system architecture. The external controller uses observation records to set timed, per-UE PRB ceilings through the same in-process call. The ceilings limit new grants. The native gNB scheduler chooses recipients and allocates bytes for the critical and background downlink flows.}
\label{fig:system-architecture}
\end{figure}

The per-UE cap originates in the E2-related LORI implementation, which maps a maximum PRB ratio to a 5G-LENA scheduler setter \cite{lena53release}. The simulator uses that setter in process with discrete caps (Fig.~\ref{fig:system-architecture}). The 0.5--2 ms periods require a fast controller close to the gNB, such as a hypothetical on-node distributed application (dApp). A conventional near-real-time RAN Intelligent Controller (RIC) operates on a longer timescale. Our tests model the timing of cap activation in simulation. The observed processing costs exclude deployed telemetry transport, command transfer and execution on commercial equipment.

We use the cap as a diagnostic constraint. E2SM-RC Radio Bearer Control specifies a QoS flow mapping action \cite{orane2smrc}. The cap keeps both the bearer mapping and the native selection rules fixed. We run 5QI~1 over PF/RR as a controlled baseline to measure how much service the ceiling can recover when recipient ranking uses throughput history. The same 5QI~1 traffic runs under stock QoS in the matched benchmark, where bearer priority enters the ranking.

\begin{table*}[!t]
\centering\footnotesize
\caption{Common settings for the NR case study. The principal population setting fixes the link configuration. Two-UE replay uses separate 26-PRB and 24-PRB panels. Population distances are horizontal. The supplement specifies the power, HARQ and decoder probes.}
\label{tab:config}
\begin{tabularx}{\textwidth}{@{}>{\raggedright\arraybackslash}p{.215\textwidth}Y@{}}
\toprule
Parameter & Setting \\
\midrule
Simulator and topology & ns-3.49 and 5G-LENA NR v5.3. Single static gNB with static UEs. \\
Carrier and allocation & 3.5 GHz carrier, 10 MHz channel bandwidth, 30 kHz subcarrier spacing, 0.5 ms all-flex slots. 24 physical resource blocks (PRBs) in the principal setting, two PRBs per RBG. \\
Two-UE stronger link & Fixed modulation and coding scheme (MCS) index 14, gNB power 35 dBm, UE~0 at 28 m and UE~1 at 20 m. HARQ and data decoding errors enabled in the main replay. \\
Two-UE error-prone link & Fixed MCS 24, UE~0 at 125 m and UE~1 at 20 m. Power 5 dBm in the 26-PRB replay and 2 dBm in the 24-PRB confirmation. HARQ and data decoding errors enabled. \\
Principal population experiments & 2, 4, 8 or 16 UEs at 28 m and population-specific azimuths. Fixed MCS 14 and gNB power 35 dBm. HARQ enabled and data decoding errors disabled. \\
Critical offers & 260 B packets, 5QI 1, principal application deadline 3 ms. Two-UE replay varies the release pattern with 45 offers per UE over 60 ms. Population release windows are 120 ms for bursts and one second for sustained tests. \\
Background offers & 1,200 B packets, 5QI 9. Two-UE stress uses 150~$\mu$s spacing and the light-background regime uses 5 ms spacing. Population panels distribute offers over UEs according to the load design. \\
Population offered load & The aggregate reference (1$\times$) offers 48 critical and 36 background packets per 120 ms, totaling 3.712 Mb/s. Multiply both rates together. The 2.5$\times$, 2.75$\times$ and 3$\times$ rates are 9.280, 10.208 and 11.136 Mb/s. \\
Default cap clock & 0.5 ms observation age, 2 ms control period and two native slots of scheduling lead. Cadence, deadline and execution variants are identified by cohort. \\
\bottomrule
\end{tabularx}
\end{table*}

\subsection{Radio and application traffic}
We use ns-3.49 and 5G-LENA New Radio (NR) v5.3 \cite{lena53}. One static next-generation base station (gNB) serves the static UEs. Table~\ref{tab:config} gives the radio and traffic regimes. Each UE carries two User Datagram Protocol (UDP) flows. The critical flow uses unacknowledged radio link control (RLC) on its dedicated 5G quality-of-service identifier (5QI) 1 bearer. Its packets have application deadlines. The background flow uses a 5QI 9 bearer and has no deadline in the application score. The scenario in Section~\ref{sec:shared} instead maps both to one bearer. In the two-UE stress setting, 1,200-byte background offers every 150~$\mu$s correspond to 64 Mb/s per UE at injection. Scheduled utilization counts occupied downlink resource-block-group symbols. Throughput counts received application bytes per unit time. Late critical packets still consume radio resources and can be counted as eventual receipts.

The 24-PRB grid follows Table~5.3.2-1 for 10 MHz, 30 kHz in Frequency Range~1 in 3GPP TS 38.104 V17.14.0 \cite{3gpp38104r17}. The older 26-PRB grid reflects less configured simulator overhead. The medium access control (MAC) and physical-layer (PHY) specifications describe multiplexing, retransmissions and grants \cite{3gpp38321r18,3gpp38214r18}. The timed cap and event order are properties of the pinned implementation.

\subsection{Native scheduling and the timed ceiling}
The external controller reads application and recent grant records and sends the base station one ceiling per UE. The native orthogonal frequency-division multiple access (OFDMA) scheduler ranks UEs for new grants. Once a UE is chosen, a separate logical-channel (LC) allocator selects the bytes that fill its transport block. The ceiling limits the grant size. Receiver and byte selection stay with the native scheduler. The cap leaves the native priority metric intact. Any redistribution follows the native ranking and logical-channel allocation rules.

The baseline uses PF ranking and round-robin (RR) LC allocation. We cross PF and stock QoS ranking with RR and QoS LC allocation. TS~23.501 V18.12.0 gives 5QI~1 and 5QI~9 default priority levels of 20 and 90 \cite{3gpp23501r18}. The pinned downlink ranker multiplies each active logical channel's throughput term by 100 minus its priority level, giving factors of 80 and 10. For the configured ordinary GBR bearer, the delay-critical GBR multiplier is inactive and the GBR reservation is zero. The experiment uses a 3 ms application deadline, distinct from the 100 ms standardized 5QI~1 packet delay budget. The native deadline diagnostic ranks feasible receivers by application deadlines and reported critical LC demand, keeping LC allocation and retransmissions on their usual paths.

A cap $c_i$ for UE $i$ limits new grants to $\lfloor c_i/2\rfloor$ resource block groups (RBGs), subject to native resources and demand. A nonbinding cap, labeled \emph{wide} in the experiment records, leaves those constraints in force. Already committed hybrid automatic repeat request (HARQ) retransmissions follow a separate path and can exceed the cap. The probes recorded two 14-PRB retransmissions under a zero cap and verified that every new grant respected the cap. The principal population setting retains HARQ support and disables data decoding errors. The matched stress cohorts record no retry RBG-symbols.

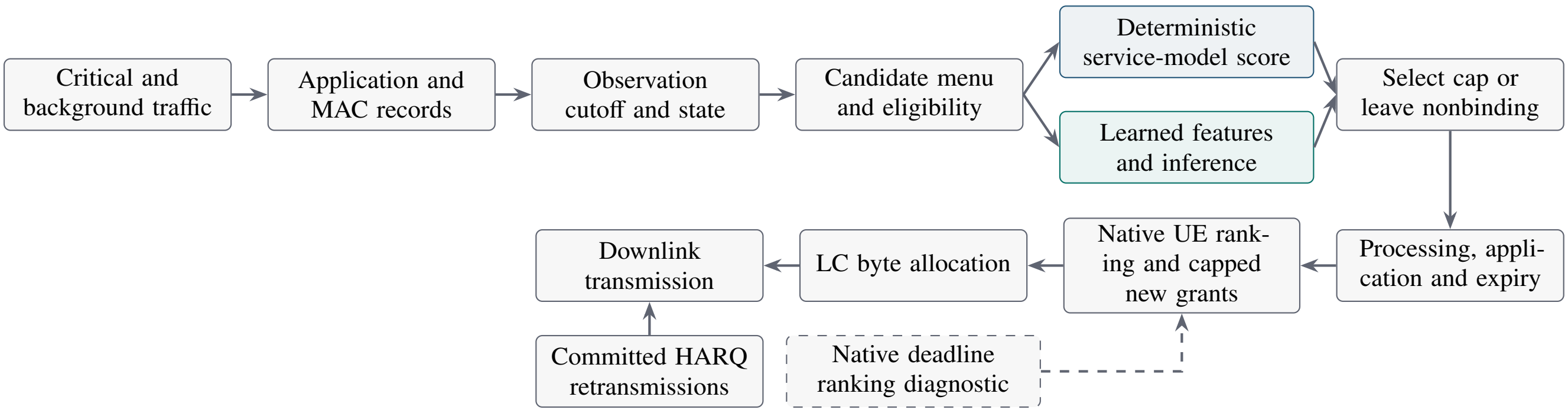
\begin{figure*}[t]
\centering
\begin{tikzpicture}[
  node distance=3.7mm and 4mm,
  every node/.style={font=\footnotesize,align=center},
  event/.style={draw=nativegray,rounded corners=2pt,minimum height=8mm,
    text width=24mm,inner sep=2pt,fill=black!3},
  policy/.style={event,draw=deadlineblue,fill=deadlineblue!8,text width=27mm},
  learned/.style={policy,draw=ridgeteal,fill=ridgeteal!8},
  direct/.style={event,dashed,text width=27mm},
  flow/.style={-{Stealth[length=2mm]},thick,draw=nativegray},
  bypass/.style={flow,dashed}
]
\node[event] (apps) {Critical and\ background traffic};
\node[event,right=of apps] (obs) {Application and MAC records};
\node[event,right=of obs] (state) {Observation cutoff\ and state};
\node[event,right=of state] (menu) {Candidate menu and eligibility};
\node[policy,right=of menu,yshift=5.9mm] (deadline) {Deterministic\ service-model score};
\node[learned,right=of menu,yshift=-5.9mm] (learned) {Learned features\ and inference};
\node[event,right=35mm of menu] (choice) {Select cap or\ leave nonbinding};
\node[event,below=11mm of choice] (worker) {Processing, application and expiry};
\node[event,left=of worker,text width=25mm] (rank) {Native UE ranking and\ capped new grants};
\node[event,left=of rank] (lc) {LC byte\ allocation};
\node[event,left=of lc] (phy) {Downlink\ transmission};
\node[direct,below=of lc] (native) {Native deadline\ ranking diagnostic};
\node[event,below=of phy] (harq) {Committed HARQ\ retransmissions};
\draw[flow] (apps) -- (obs);
\draw[flow] (obs) -- (state);
\draw[flow] (state) -- (menu);
\draw[flow] (menu.east) -- (deadline.west);
\draw[flow] (menu.east) -- (learned.west);
\draw[flow] (deadline.east) -- (choice.west);
\draw[flow] (learned.east) -- (choice.west);
\draw[flow] (choice) -- (worker);
\draw[flow] (worker) -- (rank);
\draw[flow] (rank) -- (lc);
\draw[flow] (lc) -- (phy);
\draw[flow] (harq) -- (phy);
\draw[bypass] (native.east) -| (rank.south);
\end{tikzpicture}
\caption{Control paths compared in Experiments 1--3. Cap selectors use the same timed new-grant ceiling. Native UE ranking chooses recipients and the logical-channel allocator chooses bytes. The native deadline diagnostic changes receiver ranking directly. Committed HARQ follows its own path.}
\label{fig:path}
\end{figure*}

\subsection{Observation and command activation}
In the principal setting, decisions start every 2 ms, 1 ns before a slot boundary. A decision at time $t$ sees release, receipt and grant records through $t-A$, where the observation age is $A=0.5$ ms. A busy worker skips the decision. An accepted cap becomes active when processing completes, immediately at zero modeled cost. It remains active until replaced or until expiry returns it to nonbinding. The controller discards completions at or after expiry. At the next eligible scheduling event, the native scheduler uses the active cap and plans a grant two slots ahead (Fig.~\ref{fig:path}). A proactively configured cap can influence grants before a fresh reaction sees the packet.

\section{Feasibility Framework}
\subsection{Grant-count diagnostic}
A ceiling limits a grant, but the native scheduler decides whether to fill it. To see when ceilings can reproduce a direct allocation, consider a reduced model in which RBGs are interchangeable. Both controllers start in the same state, honor the same commitments and face the same useful demand. Work-conserving fill means that the scheduler keeps assigning groups while budget, demand and caps permit. The common transition rule uses the current state and grant counts to determine the next state.
\begin{proposition}[Reduced-model grant-count equivalence]\label{prop:grant}
With interchangeable RBGs, common committed service, useful per-UE demand limits, work-conserving fill, common count-based transitions and immediate independent full-vector caps, feasible direct and cap control attain the same grant-count trajectories.
\end{proposition}
\emph{Proof.} After serving commitments at a scheduling tick, let $R$ be the remaining RBG budget and $m_i$ the number of groups that could usefully serve UE $i$. For a feasible direct allocation of $n_i$ groups to each UE, $0\le n_i\le m_i$ and $\sum_i n_i\le R$. Set each UE's cap to $n_i$ groups. If the scheduler stops short of any $n_i$, that UE still has admissible demand and the total assigned is below $\sum_i n_i\le R$. This contradicts work-conserving fill. Conversely, every capped count vector is a feasible direct allocation. Since both controllers reach the same next state after the same allocation, the argument applies at every tick.

A restricted menu on a fixed clock can reproduce only the cap vectors and activation histories it admits. In native NR, grants with identical counts can occupy different frequencies or symbols, serve different logical-channel bytes or lead to different retransmissions. Experiment~2 therefore measures both changes in grants and timely packet delivery.

\subsection{Fresh-reaction timing diagnostic}
A fresh reaction uses the packet's own release record. The controller must see that record and activate a command. The packet must also enter the RLC queue in time for the scheduler to plan the affected grant. The condition below asks whether even the earliest possible completion leaves time before the deadline.
\begin{proposition}[Necessary temporal actionability]\label{prop:timing}
Let $D_p$ be packet $p$'s absolute deadline and $\mathcal J_p$ the target slots reachable by a fresh direct reaction for bytes still needing a new grant. Let $L(j)$ be the optimistic completion time in target slot $j$. Timely completion via this path requires
\begin{equation}\label{eq:timing}
D_p \ge \min_{j\in\mathcal J_p} L(j).
\end{equation}
An empty $\mathcal J_p$ precludes timely completion via this path.
\end{proposition}

\emph{Command and target.} For release time $a_p$ and observation age $A$, a decision can see the release at or after $a_p+A$. On an infinite issue grid with phase $\phi$ and period $T$, the first candidate issue time is $d=\phi+T\lceil(a_p+A-\phi)/T\rceil$. The ceiling rounds release visibility up to the next grid tick, including that tick if they coincide. On a finite grid, use the actual eligible issues. A command issued at $d$ and processed for duration $\delta$ activates at $d+\delta$ if the worker accepted it and completion precedes expiry. A scheduling event can use the reaction only while that command is active and after the packet's RLC admission at time $q_p$. Simulator event order resolves ties. With the pinned two-slot lead, a scheduling event at slot index $k$ targets slot $j=k+2$. The set $\mathcal J_p$ contains these reachable target slots for the bytes awaiting a new grant.

\emph{Completion.} Let $b(j)$ be the start time of target slot $j$ on the 0.5 ms slot clock. In the pinned PHY, the earliest data can start at zero-based symbol index 1. One control symbol and one optimistic data symbol give $L(j)=b(j)+2\sigma+\tau-1\,\mathrm{ns}$, where $\sigma=35{,}714$ ns is the symbol duration and $\tau=100{,}000$ ns the decoder delay. Transmission starts 1 ns after the data event and occupies scheduled duration minus 2 ns. The resulting 1 ns adjustment applies to the earliest PHY-to-MAC handoff.

\emph{Proof.} Any eligible new service from the reaction must use a target in $\mathcal J_p$. Its earliest handoff is bounded below by $L(j)$, even with one data symbol and no propagation delay. Equation~\eqref{eq:timing} compares the deadline with the smallest of these bounds. A deadline earlier than every bound rules out timely completion by this path. Zero or positive slack leaves allocation, remaining service and successful decoding unresolved. Proactive caps, previously assigned bytes and committed retransmissions follow other paths. Experiment~2 shows a slot that starts before the deadline but finishes too late even under this optimistic calculation.

\subsection{Measuring the benefit of one intervention}
To measure what one cap changes, start each branch from the same verified history and state $s$. Apply cap vector $a$ for the prescribed interval and then return to the nonbinding setting $a_0$. Let $T_s(a)$ be the set of critical packets in the scoring window that meet their individual deadlines, and let $B_{su}(a)$ be the background bytes received at UE $u$ in its measurement interval. With $[x]_+=\max(x,0)$ and $|\cdot|$ denoting set size, utility in packet-equivalents is
\begin{align}
J_s(a)={}&|T_s(a)\setminus T_s(a_0)|-\lambda|T_s(a_0)\setminus T_s(a)|\notag\\
&-\frac{\beta}{B_0}\sum_u[B_{su}(a_0)-B_{su}(a)]_+ .\label{eq:utility}
\end{align}
Relative to the nonbinding action, a newly timely packet earns one unit and a newly missed deadline costs $\lambda=1.25$. A loss of $B_0=1{,}040$ background bytes at a UE costs $\beta=0.20$. Equation~\eqref{eq:utility} charges background losses separately at each UE, so improved service at one UE cannot cancel a loss at another. A useful cap exceeds 0.20 in utility. A beneficial cap also retains at least 0.95 of aggregate background bytes and 0.90 at each UE relative to the nonbinding branch.

For the finite tested menu $\mathcal{A}_s$ at state $s$, the best realized utility and the utility lost by choosing $a$ are
\begin{align}
J_s^\ast &= \max_{a\in\mathcal{A}_s} J_s(a), \label{eq:best-realized-utility}\\
\mathcal{R}_s(a) &= J_s^\ast - J_s(a). \label{eq:intervention-regret}
\end{align}
The causal mask defines an eligible subset $\mathcal{A}_s^{\mathrm{elig}}\subseteq\mathcal{A}_s$ at decision time. For eligible-menu regret, maximize over this subset in \eqref{eq:best-realized-utility}. In either case, \eqref{eq:intervention-regret} requires $a$ to belong to the reference menu. The difference between the two maxima measures how much realized utility the eligibility rules exclude on that history.

Each maximum is retrospective and conditional on the matched initial history, realized continuation, scoring window and utility definition. Global optimality, guaranteed causal attainment and upper bounds on general native NR scheduling lie outside the scope of this reference.

When continuation outcomes vary, a realized maximum can favor unusually lucky actions. Expected action utility averages across continuations. Causal policy performance also depends on which actions can be chosen from issue-time information.

\section{Common Experimental Methods}
\label{sec:methods}
Table~\ref{tab:cohorts} links the four questions to their experimental tests.

\subsection{Matched windows and full trajectories}
A matched replay asks what would have happened if a different cap vector had been applied at one decision. Each branch starts from the same verified prefix, the traffic and simulator history up to that intervention. We check the first affected target, hold the cap for the specified interval and then return to the nonbinding cap. Branches share offered traffic and the continuation rule. Different grants can change later queues or the order in which the simulator consumes random draws.

A full trajectory asks what happens when the same policy acts repeatedly. For each trace or seed block, policies face the same offered traffic, but earlier actions change the history on which each policy makes later choices. Table~\ref{tab:cohorts} summarizes the policy comparisons.

A critical offer is timely if the application receives the full packet within its deadline measured from send time. The deadline-compliant packet reception ratio (DC-PRR) divides timely receipts by all eligible critical offers, including late and missing packets in the denominator. Full trajectories count each offered packet once. Replay windows count occurrences, since windows can overlap. In complete-deadline readouts, the critical cohort consists of offers in $(t-6\,\mathrm{ms},\,t+2\,\mathrm{ms}]$, where $t$ is the issue time. We follow each offer to its own deadline. The 26-PRB replay also requires receipt by a common follow-up cutoff (Supplementary Sec.~2). Background receipts are measured from the first affected target through five slots plus the decoding span and 1~$\mu$s. Window utility $J_s(a)$ also accounts for harms and background losses.

\subsection{Candidate actions, scores, and learning}
An action is a vector of ceilings, one for each UE. The two-UE menu comprises the nonbinding action and a 4- or 12-PRB ceiling on either UE. Population menus set candidate ceilings from mean RBG allocation on observed grant-bearing slots in the previous 4~ms. They may include zero. At eight or 16 UEs, the menu can also set zero caps on two recently served UEs with no known open critical deadlines.

Selectors share the observation cutoff and candidate actions within each comparison. The deterministic deadline rule uses known packet slack and estimates of remaining resource shares to assess which UEs could use the service freed by a cap. The two-UE statistical planner also estimates demand from prior arrivals. The arrival-knowledge ablation changes the arrival input to that same approximate planner. These baselines can act on timing and workload without fitting a model to native outcomes.

The selectors trained on full menus predict matched-replay utility from issue-time inputs. For population ridge, $z_s(a)$ is the 22-feature vector for action $a$ after centering and scaling by the training means and population standard deviations. Scales below $10^{-10}$ are set to one. The predicted utility is
\begin{equation}\label{eq:ridge-prediction}
\widehat J_s(a)=b+w^\top z_s(a).
\end{equation}
Each training row $i$ has features $z_i=z_{s_i}(a_i)$ and label $J_{s_i}(a_i)$ from \eqref{eq:utility}, measured against its matched nonbinding replay. Ridge fits
\begin{equation}\label{eq:ridge-training}
\min_{b,w}\ \sum_i\big[J_{s_i}(a_i)-b-w^\top z_i\big]^2
  +\alpha\lVert w\rVert_2^2 .
\end{equation}
The unpenalized intercept $b$ is the mean training label.

Let $\tilde a_s$ maximize \eqref{eq:ridge-prediction} over the resource-aware eligible menu $\mathcal A_s^{\mathrm{elig}}$ constructed from issue-time observations, including $a_0$. Ties favor the earliest menu entry. With predicted gain $\Delta_s=\widehat J_s(\tilde a_s)-\widehat J_s(a_0)$ and validation-selected margin $m$, the controller chooses
\begin{equation}\label{eq:ridge-choice}
\pi(s)=\begin{cases}
\tilde a_s,&\Delta_s>m+10^{-10},\\
a_0,&\text{otherwise (abstain).}
\end{cases}
\end{equation}
The margin applies to each predicted gain. The 0.20 practical threshold applies to the mean realized utility gain over the deadline cap in the population offline test (Experiment~3). Supplementary Sec.~6 gives the population feature and validation details.

The population ridge fit uses 864 action rows from 64 windows on 16 traces. Rows from the same window and trace share history. Validation uses 48 windows on 12 separate traces and selects $\alpha=100$ and $m=0$. The deterministic deadline rule wins its validation tie by restricting less often.

For extreme gradient boosting (XGBoost) \cite{chen2016xgboost}, let $x=x_s(a)$ describe the candidate cap and observed state. Starting at the base score $F_0$, each round fits a regression tree $f_k$ with leaf weights $v_k$ to the residuals of the current predictor $F_{k-1}$. With training descriptors $x_i$, utilities $r_i$ and leaf penalty $\rho$, the round objective is
\begin{equation}\label{eq:trees}
\tfrac12\sum_i[r_i-F_{k-1}(x_i)-f_k(x_i)]^2
+\tfrac{\rho}{2}\|v_k\|_2^2 .
\end{equation}
After $K$ rounds the score is $\widehat J_s(a)=F_0+0.07\sum_{k=1}^K f_k(x)$. The tree fits use the default $\rho=1$. Each two-UE grid uses 35 training traces (26 and 24 PRBs), with independent validation and test traces (Supplementary Secs.~2 and~17.1). Eligible scores compete against the nonbinding score.

\emph{Learning from logged actions.} In the intermediate-load tests each independent history contributes one tuple $(s_i,a_i,r_i,p_i)$. We draw $a_i$ uniformly from $\mathcal A_{s_i}^{\mathrm{elig}}$, including $a_0$, so $p_i=1/|\mathcal A_{s_i}^{\mathrm{elig}}|$. After deadline follow-up, we assign $r_i=J_{s_i}(a_i)$ to that decision using its matched nonbinding simulation in \eqref{eq:utility}. Only the sampled action supplies a training label \cite{li2010bandit}. This feedback supports an offline contextual bandit that scores a single intervention. There is no sequential reinforcement learning or update from future policy returns.

All three logged models use the same 22 causal descriptors of caps, demand, slack and recent service. Ridge and XGBoost fit the logged rewards directly. For the bandit, use the same training standardization as ridge and clip the resulting vector $z$ componentwise to $[-6,6]$, giving $u$. Append 48 random Fourier features \cite{rahimi2007features} to obtain
\begin{equation}\label{eq:embed}
h(x)=(u,\sqrt{2/48}\cos(W^\top u+\theta)).
\end{equation}
The $22\times48$ matrix $W$ has independent normal entries of mean zero and variance $1/22$. Phases in $\theta$ are independent uniform draws on $[0,2\pi)$. With intercept $c$, coefficients $v$ and penalty $\gamma$, inverse propensity weighting gives
\begin{equation}\label{eq:ipw}
\min_{c,v}\sum_i\frac{[r_i-c-v^\top h(x_i)]^2}{p_i}
+\gamma\|v\|_2^2 .
\end{equation}
The score $c+v^\top h(x_s(a))$ and the other logged predictors use \eqref{eq:ridge-choice} with their own validation margins.

The two-UE selector likewise compares the best eligible score with the nonbinding score using a validation-selected margin. For example, 26-PRB replay eligibility requires 1,200 observed background bytes at the capped UE in the preceding 8 ms. Validation uses utility, service floors and fixed tie rules to select settings and margins. On independent offline test traces, we look up the replay outcome for the selected action. In repeated-control tests, the selected actions take effect and delivery is measured over full trajectories.

\subsection{Paired inference and decision criteria}
We pair policy outcomes by traffic trace or seed block. For percentile bootstrap intervals, we draw complete blocks with replacement and recompute the contrast on each sample. Windows, branches and processing blocks within a trace are repeated measurements. For exchanged processing profiles, we average the two duration blocks within each trace before resampling.

Contrasts within a comparison family use Bonferroni-adjusted intervals. The 26-PRB primary uses 6,000 draws and most controlled families use 20,000. Paired $t$ and symmetry-based sign-flip checks assess sensitivity. The retrospective two- and four-UE stock comparisons use nominal paired intervals with cohort-specific draw counts and seeds.

The population offline gate requires a mean utility gain of at least 0.20, a positive lower interval endpoint and background service point estimates that meet the floors. The rollout deployment screen requires at least 95\% absolute delivery and a mean gain of at least 3 percentage points (pp) over both PF and the deadline cap, with positive lower interval endpoints. It applies the service floors to the lower interval endpoints. The floors relative to the nonbinding reference are 0.95 in aggregate and 0.90 per UE at each population size. The equal-budget specialization gate additionally requires restrictive choices and the delivery thresholds against both pooled ridge and the deterministic cap (eight adjusted contrasts). Its throughput bounds are nominal. The point criteria measure practical size, and the intervals quantify uncertainty for the specified panels and endpoints.

The complete rollout screen was not in place for every cohort. An earlier intermediate-load study already used the 3 pp margin and service floors. We added the 95\% requirement after seeing the 3$\times$ overload results and before running the final intermediate-load, clock and training-size tests. The screen is therefore a retrospective reading of the overload, adaptive-radio, 16-UE, high-aperiodic and moderate-load cohorts. It was fixed in advance for the later tests, whose designs drew on earlier results. The shared-flow protocol fixed the same thresholds before testing and added a limit on background interruptions.

\section{Experimental Results}
Each experiment tests named conditions for useful learning. Experiment~1 tests \emph{need} and \emph{action space}, Experiment~2 \emph{action space} and the \emph{temporal} condition, Experiment~3 \emph{information}, \emph{gain} and \emph{delivery}, and Experiment~4 the \emph{cost} in background service and processing. Figure~\ref{fig:forest} shows which of the first conditions held in each test of Experiment~3 and whether learning then beat the fixed rule.

\subsection{Experiment 1. Control Authority and Native Scheduling}
\label{sec:need}
\emph{Conditions tested: need and action space.} We first test how much deadline loss native scheduling can recover, and whether caps can recover it too. For eight UEs under fixed-radio stress, we cross two stock UE rankers with two LC allocators while fixing the radio, traffic, bearers and resources. A native deadline diagnostic and the external cap policies see the same offered traffic.

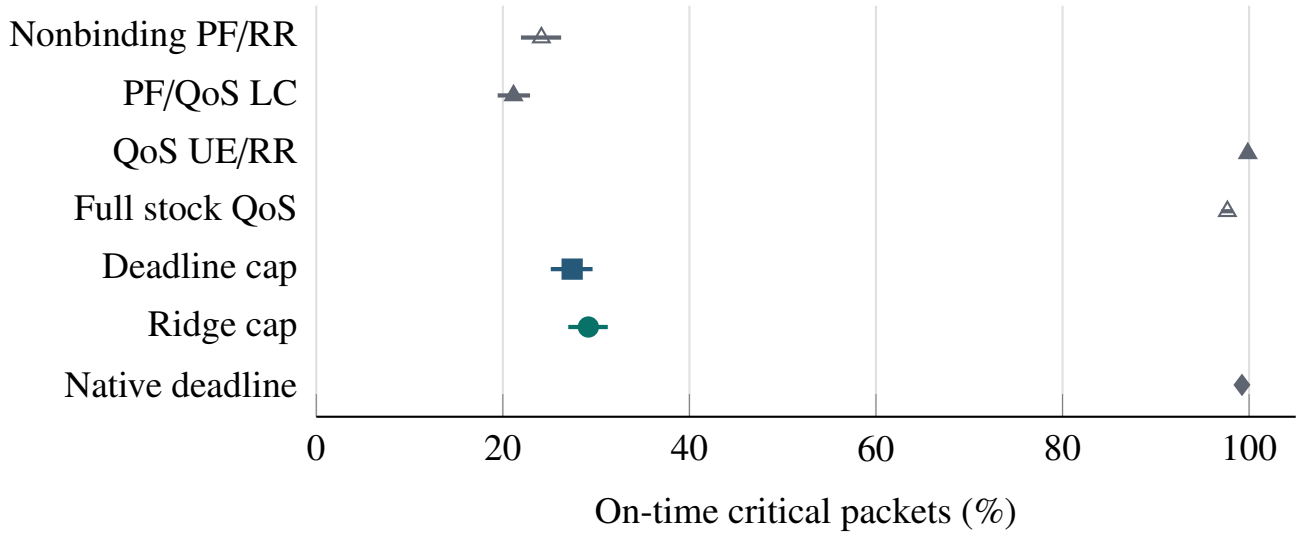
\begin{figure}[!ht]
\centering
\begin{tikzpicture}
\begin{axis}[width=.91\columnwidth,height=4.3cm,xmin=0,xmax=105,
ymin=-.55,ymax=6.55,y dir=reverse,ytick={0,1,2,3,4,5,6},yticklabels={{Nonbinding PF/RR},{PF/QoS LC},{QoS UE/RR},{Full stock QoS},{Deadline cap},{Ridge cap},{Native deadline}},
xlabel={On-time critical packets (\%)},tick label style={font=\scriptsize},label style={font=\scriptsize},
ytick style={draw=none},axis x line*=bottom,axis y line*=left,y axis line style={draw=none},xmajorgrids,grid style={black!12}]

\draw[nativegray,thick] (axis cs:21.94444,0) -- (axis cs:26.25000,0);
\addplot[only marks,mark=triangle,mark size=1.8pt,nativegray,forget plot] coordinates {(24.13194,0)};
\draw[nativegray,thick] (axis cs:19.44444,1) -- (axis cs:22.91667,1);
\addplot[only marks,mark=triangle*,mark size=1.8pt,nativegray,forget plot] coordinates {(21.14583,1)};
\draw[nativegray,thick] (axis cs:99.72222,2) -- (axis cs:99.96528,2);
\addplot[only marks,mark=triangle*,mark size=1.8pt,nativegray,forget plot] coordinates {(99.86111,2)};
\draw[nativegray,thick] (axis cs:97.01389,3) -- (axis cs:98.26389,3);
\addplot[only marks,mark=triangle,mark size=1.8pt,nativegray,forget plot] coordinates {(97.67361,3)};
\draw[deadlineblue,thick] (axis cs:25.13889,4) -- (axis cs:29.61806,4);
\addplot[only marks,mark=square*,mark size=1.8pt,deadlineblue,forget plot] coordinates {(27.43056,4)};
\draw[ridgeteal,thick] (axis cs:27.01389,5) -- (axis cs:31.25000,5);
\addplot[only marks,mark=*,mark size=1.8pt,ridgeteal,forget plot] coordinates {(29.16667,5)};
\draw[nativegray,thick] (axis cs:98.88889,6) -- (axis cs:99.54861,6);
\addplot[only marks,mark=diamond*,mark size=1.8pt,nativegray,forget plot] coordinates {(99.23611,6)};
\end{axis}
\end{tikzpicture}
\caption{Timely delivery on 20 paired 120 ms fixed-radio stress traces (2,880 critical offers per arm). Bars show nominal 95\% trace-bootstrap intervals. The paired factorial effects are reported in the supplement.}
\label{fig:stock}
\end{figure}

In this 120 ms eight-UE burst, stock QoS UE ranking with round-robin LC allocation delivers 2,876/2,880 critical packets on time (99.86\%). Native deadline ranking delivers 2,858, ridge caps deliver 840 and deadline caps deliver 790 (Fig.~\ref{fig:stock}). Occupied RBG-symbols are about 99.1\% and all arms eventually receive every critical packet. The paired effect of changing the ranker, averaged over LC allocation, is +76.13 pp [73.84, 78.52]. A cap on a donor can release PRBs. Whether urgent bytes benefit then depends on PF and the LC allocator. This contrast establishes the importance of benchmarking native scheduling before comparing learned and deterministic cap selectors.

In the 120 ms moderate-load test, PF delivers 761/768 on time, and both cap policies match that total. The stock QoS ranker delivers 768/768 with either LC allocator. QoS UE/RR also leads across the matched two- and four-UE strata. In the two-UE error-prone workload, QoS improves delivery and costs 2.19 Mb/s in background throughput. The supplement reports matched delivery and service in each stratum.

\subsection{Experiment 2. Temporal and Intervention Feasibility}
\label{sec:authority}
\emph{Conditions tested: action space and temporal.} We test whether timed ceilings redirect service to urgent bytes while those bytes can still meet their deadlines. The tests vary cap menus and control clocks from matched histories and compare cap control with direct access to an application-deadline ranker. At shared observation age and cadence on 20 paired traces, the native ranker with the same risk input delivers 58.89\% on time versus 26.25\% for the matched cap rule, a gain of 32.64 pp [30.97, 34.27]. Native ranking and cap rules express different scheduling decisions even under the shared observation clock.

\begin{figure}[!ht]
\centering
\begin{tikzpicture}[x=1.77cm,y=1cm,font=\scriptsize]
  \draw[-{Stealth[length=2mm]},nativegray] (-.05,0) -- (4.28,0);
  \foreach \x in {0,1,2,3,4} {
    \draw[nativegray] (\x,0) -- (\x,-.08);
    \node[below,text=nativegray] at (\x,-.08) {\x};
  }
  \node[below,text=nativegray] at (2,-.37) {Time from release (ms)};
  \draw[densely dashed,thresholdorange] (3,-.08) -- (3,1.14);
  \node[above,text=thresholdorange] at (3,1.14) {Deadline};
  \draw[nativegray] (0,0) -- (0,.5);
  \node[above,anchor=south west,text=black] at (0,.49) {Release};
  \draw[nativegray] (.5,0) -- (.5,.25) -- (.60,.37);
  \node[anchor=west,text=black] at (.60,.37) {Visible};
  \draw[nativegray] (1.910116,0) -- (1.910116,.76);
  \node[above,anchor=south,text=black,align=center] at (1.910116,.74)
    {First issue\\and cap application};
  \fill[nativegray] (2.910117,0) circle[radius=1.05pt];
  \draw[nativegray] (2.910117,0) -- (2.910117,.28) -- (2.86,.28);
  \node[anchor=east,text=black] at (2.85,.28) {Target slot 224};
  \fill[thresholdorange] (3.081544,0) circle[radius=1.05pt];
  \draw[thresholdorange] (3.081544,0) -- (3.30,.42) -- (3.39,.42);
  \node[anchor=west,text=thresholdorange,align=left] at (3.38,.42)
    {Earliest\\handoff};
  \draw[black] (3.974398,0) -- (3.974398,.84);
  \node[anchor=south east,text=black] at (4.22,.84) {Actual receipt};
\end{tikzpicture}
\caption{A fresh reaction reaches a target slot that begins before the deadline. The earliest possible PHY handoff still follows the deadline. Times are relative to the application release.}
\label{fig:traced-miss}
\end{figure}
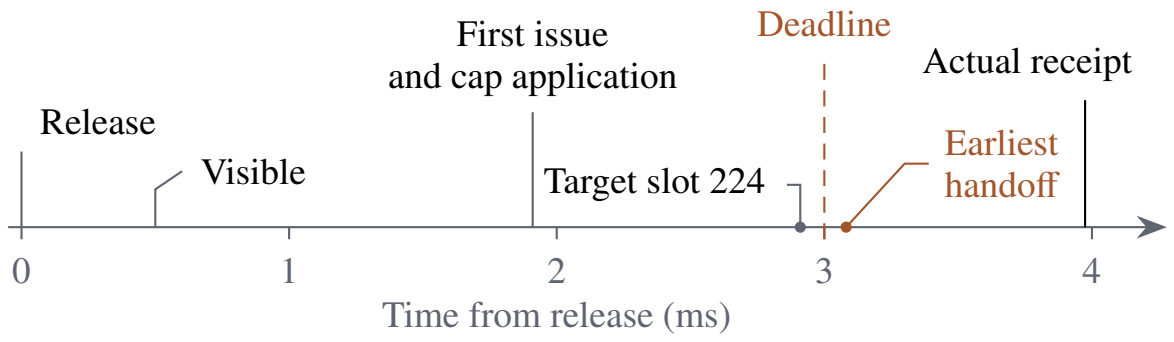

The traced miss in Fig.~\ref{fig:traced-miss} separates release, admission, observation, activation and grant lead. The first reachable slot starts 89.883~$\mu$s before the deadline, but its earliest PHY handoff follows the deadline. At matched replay windows, a binding cap can reduce a donor's allocation without supplying the timely bytes or background service required for a useful intervention. At a 3 ms deadline, shortening the cap period from 2 to 0.5 ms raises the share of observed misses that pass the timing screen from 62.7\% to 94.5\%. Only one of 12 windows at 3 ms/0.5 ms contains a beneficial action that meets the background floors. At 8 ms/2 ms, seven of 12 do. The latter comparison changes both the deadline and how long each cap is held. Supplementary Study~E2 reports the detailed clock and finite-menu analyses. The necessary timing condition screens out provably late fresh reactions. Passing it leaves successful allocation and decoding unresolved.

\subsection{Experiment 3. Incremental Learning Benefit and Generalization}
\label{sec:gain}
\emph{Conditions tested: information, gain and delivery.} We measure whether learned selectors identify useful caps from causal observations and whether the resulting choices help when made repeatedly.
\subsubsection{Offline action selection}
In the 24-PRB two-UE confirmation on 56 traces, XGBoost gains 0.308 [0.152, 0.473] packet-equivalents per decision over the validation-selected statistical cap and passes the window gate. It captures 65 of 104 beneficial opportunities in 224 windows, with 42 background violations. In the 26-PRB test it gains 0.083 [0.012, 0.167] over PF on 21 traces, below the 0.20 practical criterion. The offline four- and eight-UE ridge comparison also falls short. Offline utility and rollout delivery can disagree. A matched replay measures one cap on a common prefix followed by wide operation. Repeated caps change the histories on which future decisions depend.

\subsubsection{Burst and sustained overload}
At \OverloadLoad$\times$ load we test \OverloadBlocks{} paired blocks per population. Each arm sees the same traffic prefix for the 120 ms burst and one-second sustained horizon. We hold aggregate offered load constant across populations. Both start scoring after the common 20 ms offered warmup. We continue each run through the last scored deadline. Table~\ref{tab:long-absolute} reports absolute delivery and separate contrasts against both cap comparators.

The one-second ridge gain over deadline caps is +\RidgeSustainedGainFour{} pp at four UEs and +\RidgeSustainedGainEight{} pp at eight. The four-UE gain persists across horizons. At eight UEs it falls from +\RidgeBurstGainEight{} to +\RidgeSustainedGainEight{} pp as ridge delivery drops from \RidgeBurstEight\% to \RidgeSustainedEight\%. Pooled ridge delivers \SustainedRidge\% over one second, compared with \SustainedCap\% for the deadline cap, \SustainedPF\% for PF and \SustainedQoS\% for native QoS. The larger gain over PF reflects its low absolute delivery. Figure~\ref{fig:overload-quarters} shows that the timely delivery deficit persists after the first quarter. Both native rankers sustain near-complete delivery and higher aggregate background throughput.

In the sustained ridge traces, eight UEs carry more critical and background backlog than four, including per UE near the end (supplementary backlog figure). New grants per UE per slot fall from \GrantsFour{} to \GrantsEight{}, and RBGs per UE per slot from \GroupsFour{} to \GroupsEight{}. Candidate donors with recent service and no open critical packet are present at both sizes, and zero-cap use rises from \ZeroFour\% to \ZeroEight\% of issues. One possible explanation is that suppressing donors with smaller allocations frees too little capacity per intervention and the fixed recipient ranking can spend it on other queued traffic. The proposed allocation mechanism is a hypothesis.

\begin{figure}[!t]
\centering
\begin{tikzpicture}
\begin{axis}[ylabel={On-time delivery (\%)},ytick={0,10,20,30},width=.49\columnwidth,height=3.85cm,title={4 UEs},xlabel={Quarter end (ms)},xmin=230,xmax=1030,ymin=0,ymax=32,xtick={250,500,750,1000},xticklabel style={font=\tiny},tick label style={font=\scriptsize},label style={font=\scriptsize},title style={font=\footnotesize},grid=major,grid style={black!12},legend to name=overload-legend,legend columns=3,legend style={font=\tiny,draw=none}]
\addplot[nativegray,mark=triangle,thick] coordinates {(250,8.90000) (500,0.00000) (750,0.00000) (1000,0.00000)};
\addlegendentry{PF/RR}
\addplot[deadlineblue,mark=square*,thick] coordinates {(250,16.46667) (500,10.35000) (750,10.73333) (1000,11.30000)};
\addlegendentry{Deadline cap}
\addplot[ridgeteal,mark=*,thick] coordinates {(250,28.48333) (500,23.16667) (750,22.68333) (1000,22.83333)};
\addlegendentry{Ridge}
\end{axis}
\begin{axis}[at={(0.52\columnwidth,0)},anchor=south west,yticklabels={,,},width=.49\columnwidth,height=3.85cm,title={8 UEs},xlabel={Quarter end (ms)},xmin=230,xmax=1030,ymin=0,ymax=32,xtick={250,500,750,1000},xticklabel style={font=\tiny},tick label style={font=\scriptsize},label style={font=\scriptsize},title style={font=\footnotesize},grid=major,grid style={black!12}]
\addplot[nativegray,mark=triangle,thick] coordinates {(250,5.71667) (500,0.00000) (750,0.00000) (1000,0.00000)};

\addplot[deadlineblue,mark=square*,thick] coordinates {(250,7.51667) (500,0.43333) (750,0.55000) (1000,0.48333)};

\addplot[ridgeteal,mark=*,thick] coordinates {(250,9.21667) (500,1.33333) (750,1.15000) (1000,1.28333)};

\end{axis}
\end{tikzpicture}\\[2pt]
\pgfplotslegendfromname{overload-legend}
\caption{On-time delivery by 250 ms release quarter at 3$\times$ offered load. Each panel averages 20 paired one-second blocks. Native QoS and deadline ranking sustain near-complete delivery in both populations (Table~\ref{tab:long-absolute}).}
\label{fig:overload-quarters}
\end{figure}
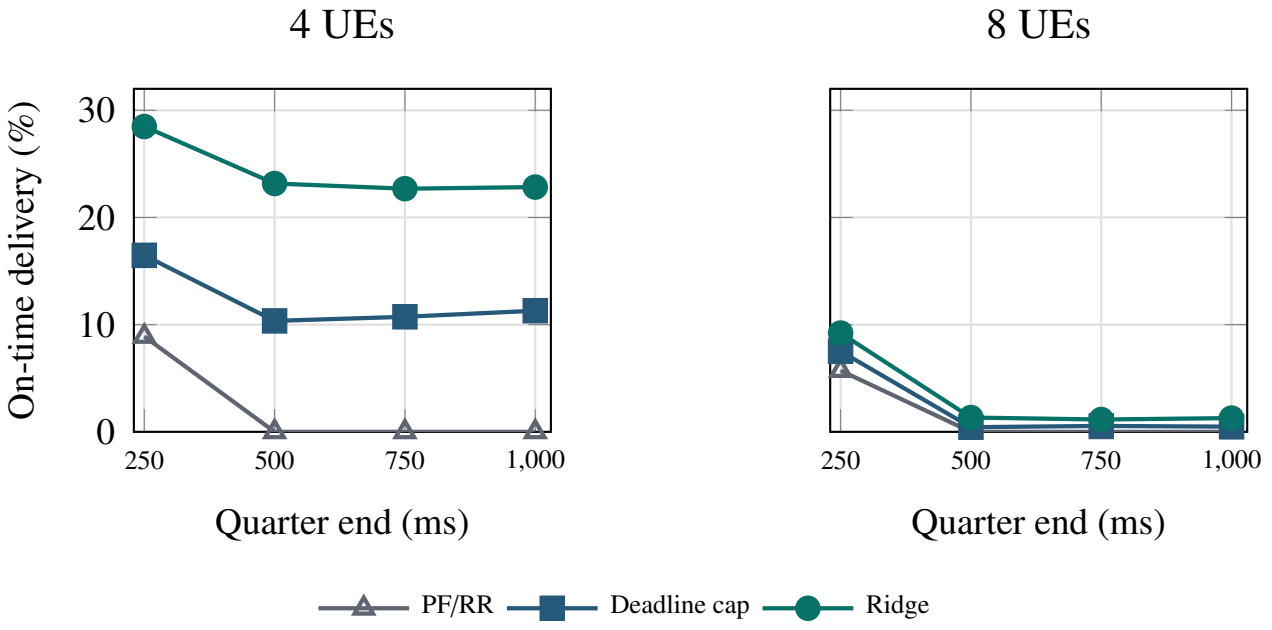
\begin{table*}[tbp]
\centering\scriptsize
\caption{Paired rollouts. Delivery is percent on time. Differences are percentage points with family-adjusted paired bootstrap intervals. Ridge is the learned arm at \(3\times\). The gate uses the 95\% absolute target, 3 pp margin and background floors.}
\label{tab:long-absolute}
\begin{tabular}{@{}llrrrrrccc@{}}
\toprule
Regime & Horizon & PF/RR & Cap & Learned & QoS & Native & vs PF/RR & vs cap & Gate \\
\midrule
4 UEs, 3$\times$ & 120 ms & 18.54 & 22.53 & 33.54 & 99.90 & 99.90 & \(+15.00\;[+12.05,+18.02]\) & \(+11.01\;[+8.65,+13.58]\) & Fail \\
4 UEs, 3$\times$ & 1 s & 2.23 & 12.21 & 24.29 & 99.87 & 99.88 & \(+22.07\;[+21.29,+22.89]\) & \(+12.08\;[+10.64,+13.59]\) & Fail \\
8 UEs, 3$\times$ & 120 ms & 11.91 & 15.21 & 17.71 & 99.97 & 99.93 & \(+5.80\;[+4.65,+6.98]\) & \(+2.50\;[+1.04,+4.20]\) & Fail \\
8 UEs, 3$\times$ & 1 s & 1.43 & 2.25 & 3.25 & 99.74 & 99.73 & \(+1.82\;[+1.61,+2.02]\) & \(+1.00\;[+0.72,+1.28]\) & Fail \\
Pooled, 3$\times$ & 120 ms & 15.23 & 18.87 & 25.62 & 99.93 & 99.91 & \(+10.40\;[+8.82,+12.03]\) & \(+6.75\;[+5.38,+8.26]\) & Fail \\
Pooled, 3$\times$ & 1 s & 1.83 & 7.23 & 13.77 & 99.80 & 99.80 & \(+11.94\;[+11.54,+12.37]\) & \(+6.54\;[+5.81,+7.31]\) & Fail \\
2.5$\times$, Ridge & 1 s & 93.12 & 93.12 & 93.02 & 99.99 & -- & \(-0.10\;[-0.26,+0.07]\) & \(-0.10\;[-0.26,+0.07]\) & Fail \\
2.5$\times$, XGBoost & 1 s & 93.12 & 93.12 & 93.08 & 99.99 & -- & \(-0.05\;[-0.18,+0.07]\) & \(-0.05\;[-0.18,+0.07]\) & Fail \\
2.75$\times$, Ridge & 1 s & 86.33 & 86.33 & 86.04 & 99.98 & -- & \(-0.29\;[-0.70,+0.06]\) & \(-0.29\;[-0.70,+0.06]\) & Fail \\
2.75$\times$, XGBoost & 1 s & 86.33 & 86.33 & 86.30 & 99.98 & -- & \(-0.03\;[-0.14,+0.00]\) & \(-0.03\;[-0.14,+0.00]\) & Fail \\
\bottomrule
\end{tabular}
\end{table*}
At intermediate load we select a deadline-cap margin on the same full-menu validation histories used for learning. The rule selects permanent abstention and both comparators produce the same delivery on the independent one-second tests. Both learned regressors have slightly lower one-second delivery than PF in the uncharged trials. Their adjusted intervals include zero. The contextual bandit also abstains throughout. Its test is uninformative about the quality of active bandit decisions.

\subsubsection{Transfer across traffic, populations and timing}
In a separate 120 ms cohort, pooled ridge delivers \ArchPooledRidge\% against \ArchPooledDeadline\% for deadline caps and \ArchPooledPF\% for PF. The +\ArchPooledGain{} pp gain over the cap [\ArchPooledLower, \ArchPooledUpper] comprises +\ArchFourGain{} pp at four UEs (\ArchFourRidge\% delivery) and +\ArchEightGain{} pp at eight (\ArchEightRidge\%). In the 16-UE 120 ms holdout ridge delivers \ArchHoldoutRidge\% and gains \ArchHoldoutGain{} pp over the cap [$-1.13$, 0.35]. At high aperiodic load over 120 ms, ridge delivers \HighRidge\% versus \HighPF\% for PF (\HighRidgeVsPF{} pp). In the two-UE aperiodic 60 ms workload, XGBoost delivers \AperiodicXGB\% versus \AperiodicPF\% for PF (\AperiodicLoss{} pp).

In the 120 ms training-size test at 3 ms/2 ms, moving from 64 to 512 windows changes ridge delivery from 28.56 to 30.87\% and XGBoost delivery from 30.09 to 32.20\%. The deadline cap delivers 29.14\%. At 8 ms/2 ms, XGBoost with 512 windows reaches 84.32\%, compared with 71.73\% for PF and 84.03\% for the cap. Very small sets fail the deployment screen. The 8-window refit and 16-window specialist deliver 73.58\% and 71.82\% at 8 ms/2 ms. Larger sets can approach the deadline cap, with no clear superiority. At that clock, XGBoost with 128 windows has higher offline utility than the 512-window fit (0.189 vs. 0.138), but lower rollout delivery (80.35\% vs. 84.32\%). The supplement reports both models, the timing-specific fits and paired-interval sensitivity.

\subsubsection{Adaptive radio conditions}
In 20 adaptive-radio 120 ms blocks, all four policies exceed 94\% timely delivery. Ridge delivers 95.59\% and gains +1.49 pp [0.42, 2.60] over deterministic caps and +0.90 pp [0.21, 1.88] over PF. Its adjusted contrast with QoS UE/RR includes zero. Ridge records 27 background interruptions of at least 4 ms versus zero for each comparator. Adaptive radio comes closest to passing the screen. It reaches 95\% delivery but misses the 3 pp margin against both comparators and the 1 pp sensitivity margin against PF.

\subsubsection{Foresight when urgent and bulk data share a flow}
\label{sec:shared}
\begin{figure*}[t]
\centering
\definecolor{refgray}{HTML}{5F6471}\definecolor{caporange}{HTML}{B85A1E}\definecolor{capblue}{HTML}{2A6FB8}
\begin{tikzpicture}
\begin{axis}[at={(0,0)},anchor=south west,width=3.9cm,height=4.1cm,scale only axis,axis x line*=bottom,axis y line*=left,tick label style={font=\scriptsize},label style={font=\scriptsize},title style={font=\footnotesize,yshift=-3pt},axis line style={black!45},tick style={black!45},grid style={black!10},xmajorgrids,ymin=.4,ymax=7.6,ytick={1,...,7},yticklabels={{QoS, separate flows},{Learned cap},{Native deadline},{One-property rule},{Reactive cap},{QoS UE/RR},{PF/RR}},xmin=65,xmax=100,xlabel={On time (\%)},title={(a) Delivery}]
\draw[black!75,line width=.7pt,densely dashed] (axis cs:95,.4) -- (axis cs:95,7.6);
\draw[refgray,line width=.8pt] (axis cs:67.284,7) -- (axis cs:74.775,7);
\addplot[only marks,mark=*,mark size=1.9pt,refgray] coordinates {(71.133,7)};
\draw[refgray,line width=.8pt] (axis cs:67.284,6) -- (axis cs:74.775,6);
\addplot[only marks,mark=*,mark size=1.9pt,refgray] coordinates {(71.133,6)};
\draw[refgray,line width=.8pt] (axis cs:71.386,5) -- (axis cs:79.010,5);
\addplot[only marks,mark=*,mark size=1.9pt,refgray] coordinates {(75.369,5)};
\draw[refgray,line width=.8pt] (axis cs:81.764,4) -- (axis cs:86.823,4);
\addplot[only marks,mark=*,mark size=1.9pt,refgray] coordinates {(84.361,4)};
\draw[caporange,line width=.8pt] (axis cs:83.587,3) -- (axis cs:89.081,3);
\addplot[only marks,mark=square*,mark size=1.9pt,caporange] coordinates {(86.429,3)};
\draw[capblue,line width=.8pt] (axis cs:93.358,2) -- (axis cs:96.491,2);
\addplot[only marks,mark=diamond*,mark size=1.9pt,capblue] coordinates {(94.973,2)};
\draw[refgray,line width=.8pt] (axis cs:95.323,1) -- (axis cs:97.968,1);
\addplot[only marks,mark=*,mark size=1.9pt,refgray] coordinates {(96.733,1)};
\end{axis}
\begin{axis}[at={(5.1cm,0)},anchor=south west,width=3.7cm,height=4.1cm,scale only axis,axis x line*=bottom,axis y line*=left,tick label style={font=\scriptsize},label style={font=\scriptsize},title style={font=\footnotesize,yshift=-3pt},axis line style={black!45},tick style={black!45},grid style={black!10},ymajorgrids,xmin=.6,xmax=3.4,ymin=0,ymax=104,xtick={1,2,3},xticklabels={None,Up to 6,6--12},xlabel={Bulk data ahead under PF (kB)},ylabel={On time (\%)},title={(b) Same bursts},legend to name=shared-legend,legend columns=3,legend style={font=\scriptsize,draw=none,/tikz/every even column/.append style={column sep=8pt}}]
\addplot[refgray,line width=.9pt,mark=*,mark size=1.9pt] coordinates {(1,94.24) (2,56.59) (3,0.00)};
\addlegendentry{PF/RR}
\addplot[caporange,line width=.9pt,mark=square*,mark size=1.9pt] coordinates {(1,97.32) (2,92.82) (3,14.11)};
\addlegendentry{Native deadline}
\addplot[capblue,line width=.9pt,mark=diamond*,mark size=1.9pt] coordinates {(1,98.18) (2,95.95) (3,76.73)};
\addlegendentry{Learned cap}
\end{axis}
\begin{axis}[at={(10.0cm,0)},anchor=south west,width=4.3cm,height=4.1cm,scale only axis,axis x line*=bottom,axis y line*=left,tick label style={font=\scriptsize},label style={font=\scriptsize},title style={font=\footnotesize,yshift=-3pt},axis line style={black!45},tick style={black!45},grid style={black!10},ymajorgrids,xmin=-4.2,xmax=6.2,ymin=0,ymax=12.6,xtick={-4,-2,0,2,4,6},ytick={0,4,8,12},xlabel={Slot relative to burst arrival},ylabel={RBGs granted to the UE},title={(c) 6--12 kB ahead}]
\fill[black!7] (axis cs:-.5,0) rectangle (axis cs:2.5,12.6);
\addplot[refgray,line width=.9pt,mark=*,mark size=1.6pt] coordinates {(-4,2.020) (-3,1.792) (-2,1.970) (-1,1.941) (0,2.069) (1,2.465) (2,2.119) (3,2.158) (4,2.386) (5,2.495) (6,2.287)};
\addplot[caporange,line width=.9pt,mark=square*,mark size=1.6pt] coordinates {(-4,1.792) (-3,1.604) (-2,1.851) (-1,1.743) (0,1.851) (1,2.129) (2,1.653) (3,11.327) (4,11.584) (5,11.257) (6,8.010)};
\addplot[capblue,line width=.9pt,mark=diamond*,mark size=1.6pt] coordinates {(-4,3.297) (-3,4.634) (-2,6.327) (-1,8.317) (0,9.228) (1,8.297) (2,8.020) (3,9.356) (4,6.525) (5,4.663) (6,2.901)};
\end{axis}
\end{tikzpicture}\\[1pt]
\pgfplotslegendfromname{shared-legend}
\caption{Urgent and bulk data in one flow, eight UEs, \SharedTraces{} paired one-second traces. (a) On-time delivery with nominal 95\% intervals. The dashed line marks the 95\% target. The last row uses separate flows and is a reference. (b) Delivery of the same bursts, grouped by the bulk data ahead of them under PF. (c) Mean RBGs granted to the receiving UE for the \SharedBigBursts{} bursts with 6 to 12 kB ahead. Shading marks the slots before a reaction to the burst can take effect. Panels (b) and (c) were analyzed after the test.}
\label{fig:shared}
\end{figure*}
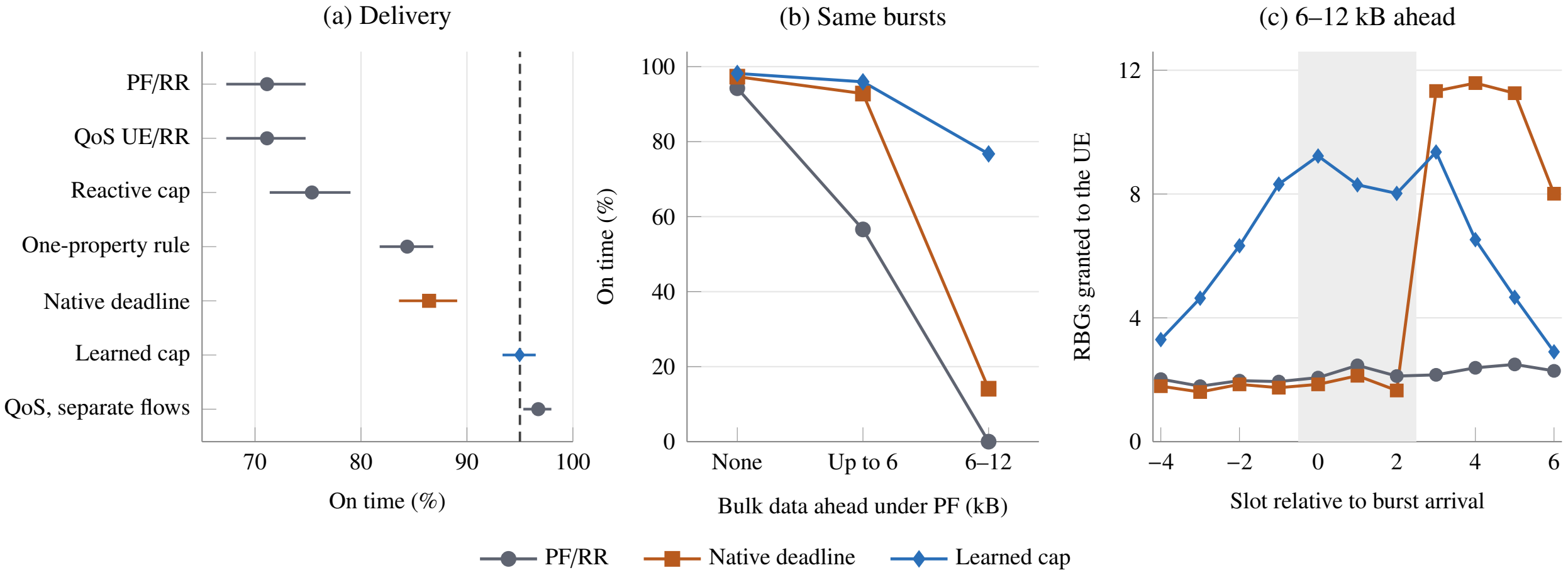

The regimes above leave open whether a learned cap can ever beat native ranking. We searched several workloads for a case in which foresight helps and constructed the following one. It was chosen because it favors learning. It demonstrates a mechanism and does not estimate how often the conditions occur.

The urgent and bulk packets of each UE share one QoS flow, as when an application multiplexes both over one encrypted connection. The base station then holds one first-in first-out queue per UE, and an urgent packet waits for the bulk data ahead of it. Eight UEs receive 18 Mb/s of background traffic over the adaptive radio. Bursts of four urgent packets with a 3 ms deadline arrive at a random UE every 25 to 55 ms. About 10 ms earlier, small packets announce the receiver through a combination of size and spacing that none of the compared controllers is told. Ten percent of announcements are false and 5\% of bursts come without one. From passive PF logs, XGBoost learns to forecast how many urgent packets each UE will receive within 3 ms. A deterministic planner shared by all cap controllers turns such forecasts into ceilings. Its settings are tuned separately for each class of forecast on the same traces. We fixed the controllers and criteria before generating \SharedTraces{} paired one-second test traces.

The learned cap delivers \SharedLearned\% on time, against \SharedPF\% for PF and for QoS (Fig.~\ref{fig:shared}a). Its gain is \SharedVsPF{} pp \SharedVsPFCI{} over both, \SharedVsDeadline{} pp \SharedVsDeadlineCI{} over native deadline ranking. Eight training traces already give \SharedFew\%. Three reasons explain the order.

\emph{QoS has nothing to rank.} Class-based ranking separates flows by priority. Here every UE has one flow of the same class, so QoS makes the same choices as PF. Placing the whole connection in the voice class changes nothing.

\emph{Deadline ranking starts too late.} The native deadline ranker sees every deadline as soon as a burst arrives. Its first grants for the burst take effect about three slots later, which uses half of the 3 ms deadline, and the bulk data ahead must still go first. With little data ahead it does well. With 6 to 12 kB ahead it delivers \SharedBigDeadline\% (Fig.~\ref{fig:shared}b).

\emph{The learned cap starts before the burst.} It lowers the ceilings of the other UEs in advance, so the grants already planned when the burst arrives go to the right UE. With 6 to 12 kB ahead, that UE receives \SharedHeadLearned{} of 12 RBGs per slot over the arrival slot and the next two, against \SharedHeadDeadline{} under deadline ranking (Fig.~\ref{fig:shared}c). After 1.5 ms, \SharedLeftLearned{} kB of bulk data remains ahead instead of \SharedLeftDeadline{} kB, and \SharedBigLearned\% of the burst packets arrive on time.

\emph{Forecast and planner contribute separately.} The reactive cap runs the planner without a forecast. It delivers \SharedReactive\%, a nominal \SharedReactiveVsPF{} pp \SharedReactiveVsPFCI{} over PF. The learned forecast adds \SharedVsReactive{} pp \SharedVsReactiveCI{}. Without the announcement inputs and with unchanged planner settings, XGBoost delivers \SharedNoCue\%. The strongest deterministic forecast without knowledge of the pattern is a rule that combines a timing window with one packet property, fitted to the same 128 training traces. It delivers \SharedRule\%, and the learned cap exceeds it by \SharedVsRule{} pp \SharedVsRuleCI{}. A linear forecast delivers \SharedLinear\%, no clear gain over the reactive cap. A reference rule that is told the true pattern delivers \SharedTold\%. Learning is thus useful here because it finds the pattern in the logs. Once the pattern is known, a deterministic rule performs similarly.

\begin{figure*}[p]
\centering
\input{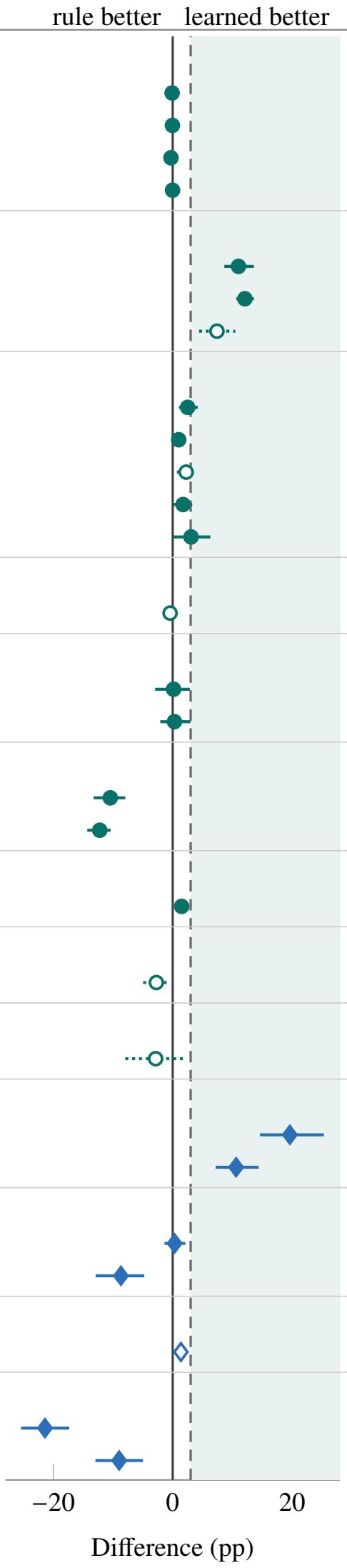}
\caption{When learning beats a fixed rule. The marks show whether each condition for useful learning held, and the points show on-time delivery of the learned policy minus that of the fixed rule. Both set caps. Better means a gain of at least 3 pp (dashed line, shading) with an interval above zero, slightly better a smaller gain with an interval above zero, no clear difference an interval that includes zero, and worse an interval below zero. Better than the rule does not mean ready to deploy. Where need is not met, native scheduling already delivers at least 95\% on time. Experiment~1 tests need and action space, Experiment~2 action space and temporal, and Experiment~4 cost. Temporal marks at eight UEs under 3$\times$ load come from Experiment~2. Marks were assigned after the tests by the criteria in the last supplementary section. Intervals are 95\% paired bootstrap intervals, adjusted within their original family or nominal, so widths are not comparable across groups. $^{*}$Constructed to favor foresight.}
\label{fig:forest}
\end{figure*}

The advantage has clear conditions. If the two streams use separate flows, QoS alone delivers \SharedSplit\%. If the announcements stop identifying the receiver, the unchanged learned cap falls to \SharedScrambledLearned\%, below PF at \SharedScrambledPF\%. The simulator's default radio buffer holds 10 kB. With 30 kB or no limit, learned delivery falls to about 88\%. The gain over PF and QoS stays above 18 pp, but the gain over deadline ranking falls to \SharedThirtyVsDeadline{} and \SharedUnlimitedVsDeadline{} pp. Charging the measured computation time lowers delivery to \SharedCharged\%.

The learned cap still fails the complete deployment screen. It clears the gain margin against PF and the reactive cap, which stands in for the deadline cap here. Its background lower bounds of \SharedBackgroundLower\% in aggregate and \SharedUELower\% per UE meet the floors. Mean delivery of \SharedLearned\% \SharedLearnedCI{} is below the 95\% target, which we keep as fixed. It also breaks the interruption limit set for this test, with \SharedGaps{} background interruptions of at least 4 ms against \SharedQoSGaps{} under QoS. The rule told the pattern fails both requirements too, with \SharedToldGaps{} interruptions. Holding other UEs back before a burst is what protects it, so a better forecast alone may not pass. The supplement gives the search history, all arms and the controls.

\subsubsection{Overall pattern of learning utility}
Figure~\ref{fig:forest} collects the paired differences between learned policies and their deterministic comparators, grouped by test setting. Beside them it marks four conditions for useful learning. Need asks whether native scheduling falls short, action space whether a cap can change the result, temporal whether there is time to act, and information whether the data shows more than the rule uses. Rows follow a rule that does not depend on the outcome. We include every repeated-control regime reported in this experiment and each learned policy whose delivery we state there. Populations appear separately, and the training-size test is represented by its largest fits and the two timing-specific fits. The figure does not cover every workload we explored. The contextual bandit is omitted because it abstained throughout.

\emph{Where learning was better.} Learning beat the fixed rule by at least 3 pp, with an interval above zero, in two conditions. The first is 3$\times$ load with four UEs, in all three tests. The second is the constructed shared-flow scenario, when a stable pattern announced each burst, the rule had not been told the pattern and the forecast was nonlinear.

\emph{Where it added little.} At 3$\times$ load with eight UEs, four of five gains are positive but below 3 pp, and the fifth interval includes zero. The gains with adaptive radio and over a rule told the pattern are also below 3 pp. No gain is detectable at intermediate load, with 16 UEs or with an 8 ms deadline and 512 training windows.

\emph{Where it was worse.} Learning lost to the rule with only 8 or 16 training windows, under irregular arrivals at eight UEs and when the announcements misled the forecast. The linear forecast also lost to the one-property rule. Several settings differ between cohorts, so the marks describe where we observed each outcome and do not isolate its cause.

\emph{How the conditions line up.} With four UEs at 3$\times$ load, a cap can help and the data shows more than the rule uses, so learning beats the rule. Native scheduling still serves these packets far better, so there is no need for the learned cap. The shared-flow scenario with a pattern unknown to the rule is the only test where need, temporal and information are all met, and learning is better there. When the rule is told the pattern, or the pattern misleads, the information condition fails and the advantage shrinks or reverses.

\subsection{Experiment 4. Computational and Deployment Costs}
\label{sec:cost}
\emph{Condition tested: cost, in processing and background service.} We measure both the deadline proxy and learned action descriptors over the same menu using batched code. The complete callable includes observation collection, causal summaries, menu construction, scoring and command preparation. Timing uses the same saved states and one core for each selector. Charging the measured durations in the simulator tests whether processing changes activation or causes missed issues. Table~\ref{tab:isolated-cost} gives isolated execution costs. The supplement reports matched activation, skips and delivery.

\begin{table}[tbp]
\centering\scriptsize
\caption{Measured execution time in \(\mu\)s (median/p95/p99). The batched controller includes collection, causal summaries, menu, action scoring, selection and command preparation.}
\label{tab:isolated-cost}
\begin{tabular}{@{}llrr@{}}
\toprule
Workload & Selector & Kernel & Pipeline \\
\midrule
Intermediate & Deadline cap & 127/236/248 & 258/479/495 \\
Intermediate & Ridge & 15/26/28 & 316/566/586 \\
Intermediate & XGBoost & 225/381/398 & 634/1034/1090 \\
Intermediate & Bandit & 46/78/85 & 373/643/662 \\
\bottomrule
\end{tabular}
\end{table}
At intermediate load, the learned pipeline medians are 1.23--2.46 times the deadline cap. Charged replay changes absolute delivery by -0.04 to +0.15 pp across the one-second tests. The worker skips 0 issues.

For 4, 8 and 16 UEs, the population stress pipeline profiles (median/p95/p99 in ms) are \DeadlineFourProfile{}, \DeadlineEightProfile{} and \DeadlineSixteenProfile{} for the deadline cap, and \RidgeFourProfile{}, \RidgeEightProfile{} and \RidgeSixteenProfile{} for ridge. Charging each selector its own profile skips \DeadlineFourOwnSkips/\RidgeFourOwnSkips{}, \DeadlineEightOwnSkips/\RidgeEightOwnSkips{} and \DeadlineSixteenOwnSkips/\RidgeSixteenOwnSkips{} issues (deadline/ridge), respectively. The balanced eight-UE replay takes first-pass samples with a maximum of \BalancedMaximum{} ms, below the 2 ms issue period, so both policies skip zero. Own profiles draw across all six passes. \PipelineLastTailCount{} of the \PipelineTailCount{} calls at or above 2 ms occur in the final pass, across both selectors and all three populations. The elapsed-time samples lack thread CPU and scheduling events, so the cause of the p99 spikes is unresolved.

These costs belong to the selectors that react to observed packets. The predictive controller of Section~\ref{sec:shared} was timed separately, on states from three validation traces. Observation summaries, forecast, menu, scoring and selection together take \SharedTimes{} ms (median/p95/p99), against \SharedReactiveTimes{} ms for the reactive cap and \SharedRuleTimes{} ms for the one-property rule. Charging these times skips \SharedSkipped{} of \SharedDecisions{} learned decisions and costs \SharedChargedLoss{} pp of delivery. The learned cap then delivers \SharedCharged\% and the rule \SharedChargedRule\%. These timings exclude record ingestion and command serialization and are not directly comparable with Table~\ref{tab:isolated-cost}. For the learned selectors in that table, the supplement reports fitting time, model size and label simulations. For the predictive controller we did not measure forecast inference on its own, fitting time, or the cost of collecting logs and tuning. Telemetry transport, drift monitoring, retraining in operation and energy were not measured for any controller.

Interruptions reveal a service cost alongside throughput. We count maximal runs of ticks with positive background queue demand and no new grants, excluding runs that contained a background receipt. Each of two moderate-load cohorts records six interruptions of at least 4 ms under ridge and zero under PF. Ridge achieves no delivery gain in either cohort. In the 120 ms eight-UE fixed-radio stress test, thresholds matter. At 2 ms, the matched ridge, QoS UE/RR and full stock QoS policies record 988, 337 and 520 interruptions, respectively. Full QoS has more interruptions at 4 ms and above. Detailed per-UE results and censoring rules accompany the supplement.

\section{Discussion}
\label{sec:discussion}
\subsection{What the experiments established}
The four experiments answer the four questions in order. Experiment~1 shows that choosing the recipient matters more than limiting its competitors. Under fixed-radio stress, native QoS and deadline ranking served almost every urgent packet, while caps on the same traffic left most of them late. Experiment~2 explains part of this gap. A cap can change grants without serving the urgent bytes, and a reaction can start before the deadline and still finish after it. Experiment~3 shows that learned caps can improve on deterministic caps, but that the gain depends on population, load and horizon and does not imply adequate service. Its last scenario shows that a learned forecast can beat native ranking under specific conditions. Experiment~4 shows that processing time, skipped decisions and background interruptions belong in the comparison. Matched replay helps diagnose individual cap actions, but repeated delivery must be measured on its own trajectories.

\subsection{The value of learning}
The value of learning depended on what it added to the information already available to the scheduler. Where urgent data had its own flow, native QoS ranking already knew which users to serve. Learned caps that reacted to observed packets then gained up to \RidgeSustainedGainFour{} pp over deterministic caps in one-second overload, yet stayed far below QoS. At intermediate load they gave no gain over PF. Figure~\ref{fig:forest} summarizes the gains over deterministic caps by condition.

The shared-flow scenario differs in three ways that matter here. Native ranking could not separate the urgent data, a stable pattern announced each burst, and the announcement left time to act. The learned forecast then exceeded the best deterministic forecasting rule without knowledge of the pattern by \SharedVsRule{} pp. The rule told the pattern performed similarly to the learned cap. The value of learning was therefore to discover the pattern from logs, while the planner that acted on it remained deterministic. An operator who can place the two streams in separate flows does not need the forecast, since QoS alone then delivers \SharedSplit\%. We found this scenario by searching for one that favors learning, so it does not show that prediction helps in general.

\subsection{The cost of learning}
Learning carries costs in processing, background service and maintenance. At intermediate load, the learned pipelines took 1.23--2.46 times the median time of the deadline cap without skipping decisions. The predictive controller was timed separately, and its p99 of \SharedPipeTail{} ms exceeds the 2 ms control period. Charging its measured time skipped \SharedSkipped{} of \SharedDecisions{} decisions and lowered delivery by \SharedChargedLoss{} pp.

The effect on background service depends on the length of interruption considered. In one-second overload, ridge had more pooled interruptions of at least 2 ms than QoS (\OneSecondPooledRidgeGapsTwo{} vs. \OneSecondPooledQoSGapsTwo{}), and QoS had more of at least 4 ms (\OneSecondPooledQoSGapsFour{} vs. \OneSecondPooledRidgeGapsFour{}). The ordering reverses with the threshold at eight UEs, while QoS has more interruptions at both thresholds at four UEs. In the shared-flow scenario, the learned cap caused \SharedGaps{} interruptions of at least 4 ms against \SharedQoSGaps{} under QoS.

A learned controller also depends on its training conditions. When the announcements stopped identifying the receiver, delivery fell from \SharedLearned\% to \SharedScrambledLearned\%, below PF. An operator would need monitoring, retraining and a tested fallback. We did not measure these costs, nor the fitting, log collection and tuning costs of the predictive controller. The measured costs are therefore a lower bound on the cost of operating it.

\subsection{Break-even decision}
\label{sec:lessons}
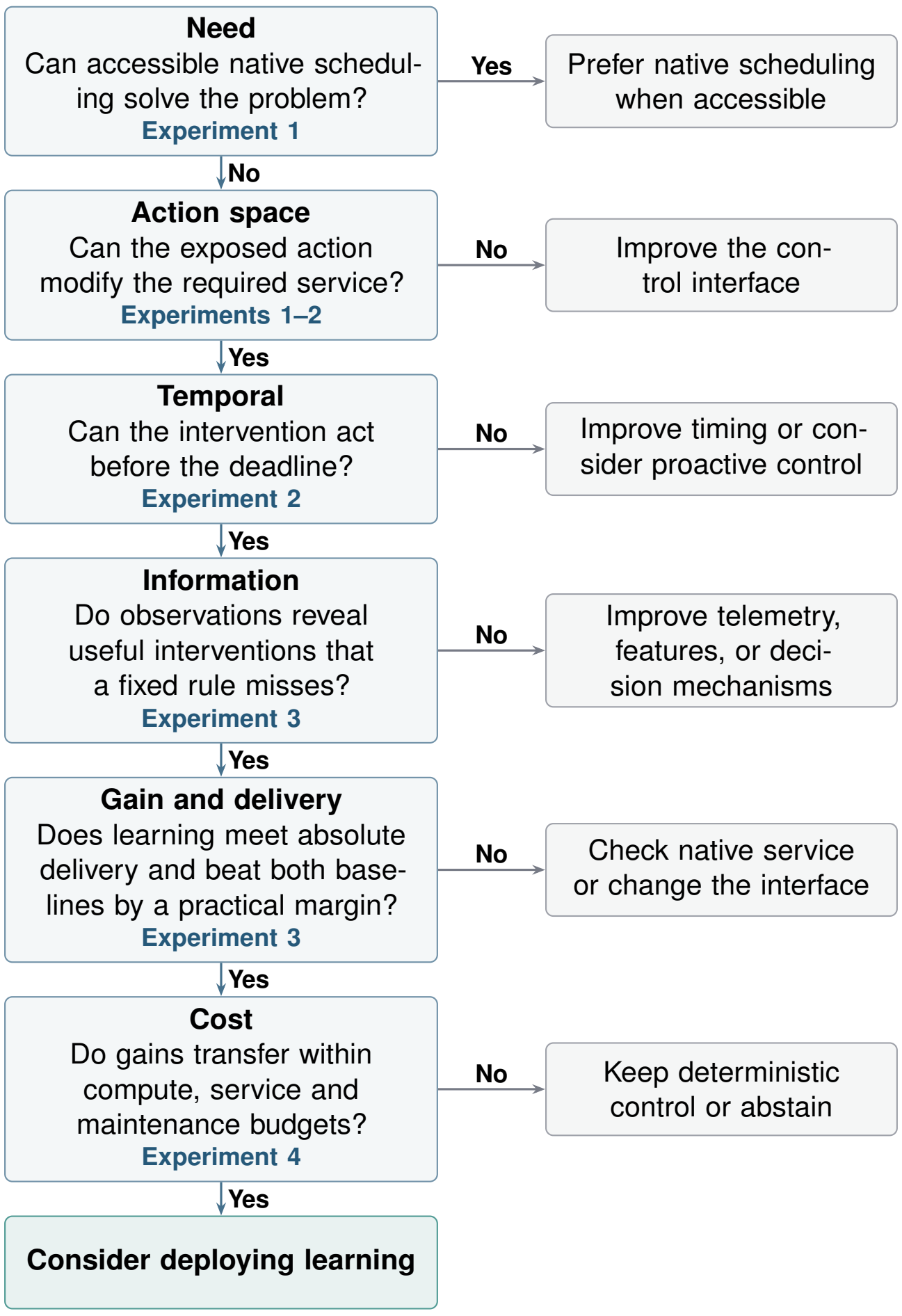
\begin{figure}[!tbp]
\centering
\begin{tikzpicture}[
  font=\footnotesize\sffamily,
  question/.style={
    draw=deadlineblue!65, fill=deadlineblue!5, text width=109pt,
    minimum height=25pt, inner xsep=4pt, inner ysep=3pt,
    align=center, rounded corners=2pt
  },
  outcome/.style={
    draw=nativegray!60, fill=nativegray!6, text width=87pt,
    minimum height=25pt, inner xsep=4pt, inner ysep=3pt,
    align=center, rounded corners=2pt
  },
  advance/.style={-{Stealth[length=3.5pt]}, draw=deadlineblue!85, semithick},
  branch/.style={-{Stealth[length=3.5pt]}, draw=nativegray!85, semithick},
  answer/.style={font=\scriptsize\sffamily\bfseries, inner sep=1.5pt}
]
  \node[question] (native) {
    \textbf{Need}\\Can accessible native scheduling solve the problem?\\[-1pt]
    {\color{deadlineblue}\scriptsize\bfseries Experiment 1}
  };
  \node[question, below=9pt of native] (authority) {
    \textbf{Action space}\\Can the exposed action modify the required service?\\[-1pt]
    {\color{deadlineblue}\scriptsize\bfseries Experiments 1--2}
  };
  \node[question, below=9pt of authority] (timing) {
    \textbf{Temporal}\\Can the intervention act before the deadline?\\[-1pt]
    {\color{deadlineblue}\scriptsize\bfseries Experiment 2}
  };
  \node[question, below=9pt of timing] (identify) {
    \textbf{Information}\\Do observations reveal useful interventions that a fixed rule misses?\\[-1pt]
    {\color{deadlineblue}\scriptsize\bfseries Experiment 3}
  };
  \node[question, below=9pt of identify] (gain) {
    \textbf{Gain and delivery}\\Does learning meet absolute delivery and beat both baselines by a practical margin?\\[-1pt]
    {\color{deadlineblue}\scriptsize\bfseries Experiment 3}
  };
  \node[question, below=9pt of gain] (justify) {
    \textbf{Cost}\\Do gains transfer within compute, service and maintenance budgets?\\[-1pt]
    {\color{deadlineblue}\scriptsize\bfseries Experiment 4}
  };
  \node[outcome, below=9pt of justify, fill=ridgeteal!9,
        draw=ridgeteal!70, text width=109pt] (deploy) {
    \textbf{Consider deploying learning}
  };

  \node[outcome, right=29pt of native] (use-native) {
    Prefer native scheduling when accessible
  };
  \node[outcome, right=29pt of authority] (interface) {
    Improve the control interface
  };
  \node[outcome, right=29pt of timing] (clock) {
    Improve timing or consider proactive control
  };
  \node[outcome, right=29pt of identify] (telemetry) {
    Improve telemetry, features, or decision mechanisms
  };
  \node[outcome, right=29pt of gain] (simpler) {
    Check native service or change the interface
  };
  \node[outcome, right=29pt of justify] (defer) {
    Keep deterministic control or abstain
  };

  \draw[advance] (native) -- node[answer,right] {No} (authority);
  \draw[advance] (authority) -- node[answer,right] {Yes} (timing);
  \draw[advance] (timing) -- node[answer,right] {Yes} (identify);
  \draw[advance] (identify) -- node[answer,right] {Yes} (gain);
  \draw[advance] (gain) -- node[answer,right] {Yes} (justify);
  \draw[advance] (justify) -- node[answer,right] {Yes} (deploy);

  \draw[branch] (native) -- node[answer,above] {Yes} (use-native);
  \draw[branch] (authority) -- node[answer,above] {No} (interface);
  \draw[branch] (timing) -- node[answer,above] {No} (clock);
  \draw[branch] (identify) -- node[answer,above] {No} (telemetry);
  \draw[branch] (gain) -- node[answer,above] {No} (simpler);
  \draw[branch] (justify) -- node[answer,above] {No} (defer);
\end{tikzpicture}
\caption{Decision sequence for a restricted RAN interface. Deployment requires absolute delivery, a practical gain over both comparators, sustained background service and acceptable execution and maintenance costs.}
\label{fig:learning-decision}
\end{figure}

Figure~\ref{fig:learning-decision} starts with accessible native scheduling, then checks whether the exposed action can change service and take effect before the deadline. Matched windows distinguish limits on the cap interface from errors in choosing actions. The rollout asks whether those actions produce useful absolute service on independent traffic blocks.

Figure~\ref{fig:forest} marks the first four conditions for each test, and the supplement lists every experiment against all of them. Beating a fixed rule is not enough. With four UEs at 3$\times$ load, the action space, information and gain conditions are met, but need and delivery are not. Native ranking serves almost every deadline that the learned caps miss. With adaptive radio, delivery is met, but there is little need and the gain is below 3 pp. The shared-flow scenario with a stable pattern unknown to the rule is the only test that meets need, temporal, information and gain together. It narrowly misses the delivery target and interrupts background service more often than QoS.

We use 95\% on-time delivery as an absolute requirement and 3 pp as a practical gain convention. To pass, a learner must reach the absolute target and clear the gain margin against both PF and the deadline cap, with the paired lower endpoints above zero. The lower throughput bounds must reach 95\% overall and 90\% per UE relative to PF. The sensitivity grid uses absolute targets of 90, 95 and 99\% and gains of 1, 2, 3 and 5 pp. The four-UE sustained gain clears the relative thresholds, while its \RidgeSustainedFour\% delivery falls below every absolute target. At eight UEs, both the gain and the absolute delivery are smaller. On this grid the learned cap in the shared-flow scenario passes at the 90\% target for every margin and fails at 95 and 99\%, before its interruption limit is considered. An operator can set different thresholds and must also specify limits for interruption frequency and execution tails.

\subsection{Limitations}
All results come from one simulator, with a single cell and static UEs. The controller runs in the same process as the simulated base station, so telemetry and command transport are not included. The cap is one restricted interface, and other interfaces may leave learning more or less room. Complete policies were tested for at most one scored second per trace, which does not cover slow changes in traffic or radio conditions. The shared-flow scenario covers one load, deadline, burst size and population. Its lead over native deadline ranking also shrinks below 3 pp with larger radio buffers. The deployment screen reflects our choice of thresholds and was applied retrospectively to the earlier cohorts.

\section{Conclusion}
We asked when learning adds enough to justify deployment behind a restricted RAN interface. No tested regime met the deployment screen. In the tested overload and intermediate-load regimes, where urgent data has its own flow, native QoS ranking was sufficient for timely delivery. Caps that react to observed packets, learned or not, were insufficient there. During one-second overload, learned caps delivered \RidgeSustainedFour\% on time for four UEs and \RidgeSustainedEight\% for eight, against \SustainedQoS\% pooled for native QoS.

In a scenario constructed to favor foresight, a learned cap delivered \SharedLearned\% on time against \SharedPF\% for PF and QoS. It won because urgent data was hidden behind bulk data in the same flow and because it acted before the burst arrived. That advantage needs a stable announcement and disappears when the flows are separated. The learned cap also missed the delivery target and interrupted background service more often than QoS, so the result does not show readiness for deployment. Operators should first check whether native scheduling can identify the urgent data, and consider learning when it cannot and a predictable pattern leaves time to act.

\section*{Declaration of competing interest}
No competing interests are declared.

\section*{Funding}
The study received no external funding.

\section*{CRediT author contributions}
Gerasimos Papanikolaou-Ntais: Conceptualization, Methodology,
Software, Validation, Formal analysis, Investigation,
Data curation, Visualization, Writing -- original draft,
Writing -- review \& editing.
Athanasios Kanavos: Writing -- review \& editing.
Alexandros Kaloxylos: Writing -- review \& editing.

\section*{Data availability}
The simulator code and analysis scripts~\cite{zenodosoftware} and the experimental dataset~\cite{zenododataset} are deposited on Zenodo. The deposited files are openly available. The review package supplied with the submission contains code, manifests and raw and processed outputs for the extended evaluation and saved analysis outputs for the later studies. For the shared-flow scenario, it contains per-trace outcomes and hashes of the raw traces.

\section*{Supplementary material}
The accompanying supplementary material contains proofs, experimental protocols, cohort results, timing and background-service analyses, and the complete condition matrix.

\section*{Declaration of generative AI and AI-assisted technologies in the manuscript preparation process}
During the preparation of this work, the authors used OpenAI ChatGPT 5.6 to assist with manuscript language readability, analysis scripts and experiment analysis. The authors take full responsibility for the content of the article.

\bibliographystyle{elsarticle-num}
\bibliography{references}
\end{document}